\documentclass[11pt,a4paper]{article}
\usepackage[T1]{fontenc}
\usepackage[utf8]{inputenc}
\usepackage{lmodern}
\usepackage[margin=29mm]{geometry}
\usepackage{amsmath,amssymb,amsthm,mathtools,mathrsfs}
\usepackage{microtype,enumitem,needspace}
\usepackage[all,defaultlines=3]{nowidow}
\usepackage{tikz,float}
\usetikzlibrary{arrows.meta,calc,decorations.pathreplacing}
\definecolor{ink}{HTML}{153D5A}
\definecolor{sea}{HTML}{006862}
\definecolor{ochre}{HTML}{975009}
\usepackage[colorlinks=true,linkcolor=ink,citecolor=sea,urlcolor=ink]{hyperref}
\usepackage{aliascnt}
\usepackage[nameinlink,noabbrev,capitalise]{cleveref}
\newtheorem{theorem}{Theorem}[section]
\newaliascnt{lemma}{theorem}
\newtheorem{lemma}[lemma]{Lemma}
\aliascntresetthe{lemma}
\newaliascnt{corollary}{theorem}
\newtheorem{corollary}[corollary]{Corollary}
\aliascntresetthe{corollary}
\AddToHook{env/theorem/before}{\Needspace{5\baselineskip}}
\AddToHook{env/lemma/before}{\Needspace{5\baselineskip}}
\AddToHook{env/corollary/before}{\Needspace{5\baselineskip}}
\DeclareMathOperator{\scol}{scol}
\DeclareMathOperator{\wcol}{wcol}
\DeclareMathOperator{\SReach}{SReach}
\DeclareMathOperator{\Proj}{Proj}
\newcommand{\Cc}{\mathscr C}
\newcommand{\oo}{\mathcal O}
\title{Strong coloring numbers and shallow minors}
\author{Sebastian Siebertz\\[3pt]\small University of Bremen\\
\small\texttt{\href{mailto:siebertz@uni-bremen.de}{siebertz@uni-bremen.de}}}
\date{}
\hypersetup{pdftitle={Strong coloring numbers and shallow minors},pdfauthor={Sebastian Siebertz}}
\begin{document}
\maketitle
\begin{abstract}
\noindent
Let~$G$ be a graph and let~$L$ be a linear order of its vertices.
We say that a vertex~$v$ strongly~$r$-reaches a vertex~$w$ if~$v=w$ or if~$w$ precedes~$v$ in~$L$ and there is a path of length at most~$r$ from~$v$ to~$w$ such that all internal vertices of the path come after~$v$ in~$L$.
We prove that for every graph~$G$ there exists a single order~$L$ such that for every integer~$r\ge1$ each vertex strongly~$r$-reaches at most
\[
  C\bigl(r\nabla_{r-1}(G)\bigr)^6
\]
vertices, where~$C$ is an absolute constant and~$\nabla_s(G)$ denotes the maximum density of a depth-$s$ minor of~$G$.
Furthermore, such an order can be computed in polynomial time.
As a consequence, a class of graphs has polynomial expansion if and only if its strong coloring numbers are bounded by a polynomial in the radius, which answers a question of Joret and Wood.

Our second contribution concerns sparse neighborhood covers.
We prove that every graph~$G$ admits an $r$-neighborhood cover of radius at most~$3r-1$ and multiplicity at most~$2r\,\scol_{4r-2}(G)$ for every integer~$r\ge1$.
Together with our first result this gives covers of linear radius and polynomial multiplicity on every class of polynomial expansion.

As a side result, we characterize bounded and polynomial expansion in terms of neighborhood separators and projections.
Answering a question of Dvo\v r\'ak, Ossona de Mendez and Wu, we construct a class of graphs of unbounded average degree for which the Hall ratios of all depth-$s$ minors are bounded by a function of~$s$.
\end{abstract}

\section{Introduction}

It is well known that a graph~$G$ is $k$-degenerate if and only if its vertices can be ordered in such a way that each vertex has at most~$k$ earlier neighbors~\cite{LickWhite1970}.
A natural way to generalize this notion is to start at a vertex~$v$ and follow a path of length at most~$r$, stopping as soon as we reach a vertex smaller than~$v$.
The strong coloring numbers, introduced by Kierstead and Yang~\cite{KiersteadYang}, measure how many different vertices we may reach in this way.

More formally, let~$G$ be a graph, let~$L$ be a linear order of~$V(G)$ and let~$r\ge1$ be an integer.
We say that a vertex~$w$ is \emph{strongly $r$-reachable} from a vertex~$v$ with respect to~$L$ if~$w=v$ or if~$w<_L v$ and there exists a path of length at most~$r$ between~$v$ and~$w$ such that~$v<_L u$ for all internal vertices~$u$ of the path.
We also say that~$v$ \emph{strongly $r$-reaches}~$w$ and denote by~$\SReach_r[G,L,v]$ the set of all vertices which are strongly~$r$-reachable from~$v$ with respect to~$L$.
The \emph{width} of~$L$ at radius~$r$ is the maximum size of such a set, and the \emph{strong $r$-coloring number} of~$G$ is the minimum width over all linear orders of~$V(G)$, that is,
\[
  \scol_r(G,L)=\max_{v\in V(G)}|\SReach_r[G,L,v]|
  \quad\text{and}\quad
  \scol_r(G)=\min_L\scol_r(G,L).
\]

Note that~$\scol_1(G)$ is exactly the degeneracy of~$G$ plus one, as every vertex strongly~$1$-reaches itself.

A vertex~$w$ is \emph{weakly $r$-reachable} from~$v$ if~$w$ is the smallest vertex on a path of length at most~$r$ between~$v$ and~$w$.
Replacing strong by weak reachability in the definition of~$\scol_r(G)$ gives the \emph{weak $r$-coloring number}~$\wcol_r(G)$.

One of the main reasons for the interest in the strong coloring numbers is their close connection with the densities of shallow minors.
Recall that a \emph{depth-$s$ minor model} of a graph~$H$ in a graph~$G$ assigns to every vertex~$x$ of~$H$ a nonempty set~$B_x\subseteq V(G)$, called the \emph{branch set} of~$x$, such that the sets are pairwise disjoint, each set induces a connected subgraph of radius at most~$s$, and for every edge~$xy$ of~$H$ there is an edge of~$G$ joining~$B_x$ and~$B_y$.
We call~$H$ a \emph{depth-$s$ minor} of~$G$ if such a model exists and denote by~$\nabla_s(G)$ the maximum of~$|E(H)|/|V(H)|$ over all depth-$s$ minors~$H$ of~$G$.
Ne\v set\v ril and Ossona de Mendez~\cite{GradI} introduced the following notion of \emph{bounded expansion}:
a class~$\Cc$ of graphs has bounded expansion if for every integer~$s\ge0$ there exists a number~$f(s)$ such that~$\nabla_s(G)\le f(s)$ for all~$G\in\Cc$.
If~$f$ can be chosen to be a polynomial, then~$\Cc$ has \emph{polynomial expansion}.

Zhu~\cite{Zhu2009} proved that a class~$\Cc$ of graphs has bounded expansion if and only if for every integer~$r\ge1$ the strong $r$-coloring numbers of the graphs in~$\Cc$ are bounded by a constant depending only on~$\Cc$ and~$r$.
If we are given an expansion bound~$f$ for the class, it is hence natural to ask how large this constant has to be in terms of~$r$ and~$f$.
A result of Dvo\v r\'ak \mbox{\cite[Lemma~5]{DvorakDomination2013}}, together with a bound which we proved with Grohe, Kreutzer, Rabinovich and Stavropoulos~\cite[Theorem~3.1]{GroheEtAlColoringCovering}, gives
\[
  \scol_r(G)\le \bigl(C r\nabla_{r-1}(G)^3\bigr)^r
\]
for some absolute constant~$C$.
Even if~$f$ is a polynomial, this gives only a bound of the form~$2^{\oo(r\ln r)}$.
The intermediate parameter in this argument is the $r$-admissibility, where we require the paths from a vertex~$v$ to smaller vertices to be pairwise disjoint apart from~$v$.
For the inequalities relating the three generalized coloring numbers we refer to Dvo\v r\'ak~\cite{DvorakDomination2013} and to our survey on the generalized coloring numbers~\cite{SiebertzSurvey}.

For several classes of graphs much better bounds were known.
Together with van den Heuvel, Ossona de Mendez, Quiroz and Rabinovich~\cite{VanDenHeuvelEtAl2017} we proved that on every class excluding a fixed minor the strong coloring numbers grow at most linearly with~$r$, and that even the weak coloring numbers are bounded by a polynomial in~$r$.
For planar graphs, for example, we obtained the bound~$\scol_r(G)\le5r+1$.
It is therefore natural to ask how far one can relax the assumption that the graphs exclude a fixed minor and still obtain a polynomial bound.

Joret and Wood asked whether for every class of polynomial expansion the strong coloring numbers are in fact bounded by a polynomial in~$r$~\cite[Problem~9, parts~(1) and~(2)]{EsperetRaymond2018}.
They stated the question for classes closed under taking subgraphs, an assumption which we may always make, as taking the closure under subgraphs preserves the expansion bound.
The question was also raised by Bousquet et al.~\cite[Question~1]{ShallowBrambles} in their work on shallow brambles.

In our recent paper on this question~\cite{SiebertzProbabilistic} we obtained two probabilistic characterizations of polynomial expansion.
For the first characterization we introduced the \emph{fractional strong} \mbox{\emph{$r$-coloring number}}~$\operatorname{fscol}_r(G)$ of a graph~$G$.
This is the smallest number~$B$ for which there exists a probability distribution on the orders of~$V(G)$ such that for every vertex~$v$ the expected number of vertices strongly~$r$-reachable from~$v$ is at most~$B$.
We proved that a class~$\Cc$ has polynomial expansion if and only if there exists a polynomial~$F$ such that~$\operatorname{fscol}_r(G)\le F(r)$ for every~$G\in\Cc$ and every integer~$r\ge1$.
Although the same distribution works for all vertices of~$G$, we could not resolve how to choose one order in which the reachability sets of all vertices are small at the same time.

In the second characterization we allowed to delete a small set of vertices.
More precisely, we proved that a class has polynomial expansion if and only if there exists a polynomial~$P$ such that for every graph~$G$ in the class and every~$0<\varepsilon<1$ we can choose a random proper subset~$B$ of~$V(G)$ such that~$\Pr(v\in B)\le\varepsilon$ for every vertex~$v$ and, in every outcome,
\[
  \scol_r(G-B)\le P(r)\ln(1/\varepsilon)\qquad\text{for all integers }r\ge1.
\]

Here the same set~$B$ works for all radii, while we may choose a different order of~$G-B$ for each radius.

For classes of polynomial expansion and bounded maximum degree we could in fact answer the question of Joret and Wood in the affirmative.
The idea was to first construct a sparse neighborhood cover and then use the cover to combine orders which we had computed locally into one order of the whole graph.
This was our original motivation for studying neighborhood covers in classes of polynomial expansion.
More precisely, assuming that~$\nabla_{s-1}(G)\le cs^d$ for all~$s\ge1$, we proved in~\cite{SiebertzProbabilistic} that
\[
  \scol_r(G)\le C\Delta^2r^a
\]
if~$G$ has maximum degree at most~$\Delta$.
We then used the standard decomposition tools to extend the result to graphs excluding a fixed topological minor, obtaining the bound~$\scol_r(G)\le Ch^7r^a$ if~$G$ contains no subdivision of~$K_h$, where in both bounds~$C$ and~$a$ depend only on~$c$ and~$d$.

\paragraph{One order for all radii.}
There is a second question which is closely related to the first one.
In the definition of~$\scol_r(G)$ we may choose a different order for every radius~$r$, and it is not clear why an order which is good for one radius should also be good for the other radii.
In our work with Kreutzer, Pilipczuk and Rabinovich~\cite{KreutzerEtAl2016} we proved that for classes excluding a fixed topological minor one can find a single order witnessing bounds on the weak coloring numbers for all radii simultaneously.
Van den Heuvel and Kierstead~\cite{UniformOrderings} proved that for every class~$\Cc$ of bounded expansion there exists a function~$g$ such that for every graph~$G\in\Cc$ there is a single order~$L$ with~$\scol_r(G,L)\le g(r)$ for all~$r\ge1$.
In our survey~\cite[Section~3.3 in the full version]{SiebertzSurvey} we gave a second proof of this result.
Assume now that we have a polynomial bound on the strong coloring numbers of the graphs in~$\Cc$ when we are allowed to choose the orders separately.
Can we then also choose~$g$ to be a polynomial?
McCarty~\cite[p.~75]{McCarty} attributes this question to van den Heuvel and Kierstead.

In this paper we resolve the question of Joret and Wood in full and at the same time answer the question of van den Heuvel and Kierstead in the affirmative.
The order which we construct works for all radii at the same time.
In fact, we prove the following bound for individual graphs, which also answers Problems~3.19 and~3.20 in the full version of our survey~\cite{SiebertzSurvey}.

\begin{theorem}\label{thm:main}
There is an absolute constant~$C$ such that every graph~$G$ admits a vertex order~$L$ satisfying
\[
   \scol_r(G,L)\le C\bigl(r\nabla_{r-1}(G)\bigr)^6
   \qquad\text{for every integer }r\ge1.
\]
Furthermore, given~$G$, such an order can be computed in deterministic polynomial time.
\end{theorem}

\begin{corollary}\label{cor:equivalence}
A class~$\Cc$ of graphs has polynomial expansion if and only if there exists a polynomial~$P$ such that~$\scol_r(G)\le P(r)$ for every~$G\in\Cc$ and every integer~$r\ge1$.
Equivalently, there exists a polynomial~$Q$ such that for every~$G\in\Cc$ there is a single order~$L$ with~$\scol_r(G,L)\le Q(r)$ for all~$r\ge1$.
\end{corollary}

\begin{proof}
Assume first that~$\nabla_{s-1}(G)\le cs^d$ for all~$G\in\Cc$ and~$s\ge1$, where~$c\ge1$ and~$d$ is a nonnegative integer.
Then by \cref{thm:main} we may choose~$Q(r)=C c^6r^{6(d+1)}$, which of course also gives the first assertion with~$P=Q$.

The converse is due to Norin, as noted by Esperet and Raymond~\cite[Observation~10]{EsperetRaymond2018}.
For the proof we refer to our first paper~\cite{SiebertzProbabilistic}.
\end{proof}

We find it extremely satisfying that the strong coloring numbers play much the same role for the densities of shallow minors as the admissibility does for the densities of shallow topological minors.
To see the analogy, let~$\widetilde\nabla_s(G)$ denote the maximum density of a depth-$s$ topological minor of~$G$.
Writing the bound on the $r$-admissibility which we proved with Grohe, Kreutzer, Rabinovich and Stavropoulos~\cite[Theorem~3.1]{GroheEtAlColoringCovering} alongside the bound of \cref{thm:main}, we have
\[
  \begin{aligned}
    \operatorname{adm}_r(G)&\le 6r\widetilde\nabla_{r-1}(G)^3,\\
    \scol_r(G,L)&\le C\bigl(r\nabla_{r-1}(G)\bigr)^6.
  \end{aligned}
\]

The distinction between the two densities is important, as~$\widetilde\nabla_{r-1}(G)$ can be much smaller than~$\nabla_{r-1}(G)$.
What the two bounds have in common is that in each case we obtain a polynomial of low degree in~$r$.
For the strong coloring numbers we can even choose the same order~$L$ for all radii.
We should point out that the constant~$C$ we obtain from our proof is very large compared with the factor~$6$ in the bound for the admissibility, although we have also made no attempt to optimize it.

\paragraph{Neighborhood covers.}
Our second contribution concerns the construction of sparse neighborhood covers, a problem which goes back to the work of Awerbuch and Peleg~\cite{AwerbuchPelegPartitions}.
The aim is to cover the graph by connected subgraphs of small radius in such a way that the whole $r$-neighborhood of every vertex is contained in one of the subgraphs and at the same time every vertex belongs to only a few of them.

More precisely, we call a nonempty set~$X\subseteq V(G)$ a \emph{cluster} if~$G[X]$ is connected.
The radius of~$X$ is the radius of~$G[X]$ (sometimes called \emph{strong radius} in this context to stress that we measure distances in the subgraph induced by the cluster).
We denote by~$N_r^G[v]$ the set of vertices at distance at most~$r$ from~$v$ in~$G$, and say that~$X$ \emph{pads} the $r$-neighborhood of~$v$ if~$N_r^G[v]\subseteq X$.
An \emph{$r$-neighborhood cover} of~$G$ is a family of clusters such that every $r$-neighborhood is padded by some cluster of the family.
Its \emph{multiplicity} is the maximum number of clusters to which any one vertex belongs.

In the proof of the bounded degree case in~\cite{SiebertzProbabilistic} we constructed $r$-neighborhood covers of radius at most~$Cr^2\ln\Delta$ and multiplicity at most~$Cr\ln\Delta$, where~$\Delta$ bounds the maximum degree and~$C$ depends only on the expansion bound.
This led us to ask whether we could obtain covers of polynomial multiplicity on every class of polynomial expansion, independently of the maximum degree, and whether we could at the same time make the radius linear in~$r$.

In our work with Grohe and Kreutzer on first-order model checking~\cite{GroheKreutzerSiebertz2017} we proved that every graph~$G$ admits an $r$-neighborhood cover of radius at most~$2r$ and multiplicity at most~$\wcol_{2r}(G)$.
This bound can be superpolynomial even on classes of linear expansion~\cite{GroheEtAlColoringCovering}.
In \cref{sec:covers} we prove the following bound in terms of the strong coloring numbers, independently of \cref{thm:main}.

\begin{theorem}\label{cor:cover-intro}
For every graph~$G$ and every integer~$r\ge1$ there exists an $r$-neighborhood cover of~$G$ of radius at most~$3r-1$ and multiplicity at most~$2r\,\scol_{4r-2}(G)$.
\end{theorem}

Together with \cref{thm:main} this gives $r$-neighborhood covers of linear radius and polynomial multiplicity on every class of polynomial expansion.

Can we also obtain radius~$2r$, as in our earlier construction with Grohe and Kreutzer?
We show that we can indeed do so, and that in this case it even suffices to bound~$\scol_{2r}(G)$.
The price we pay is that our bound on the multiplicity is now
\[
  (r+1)\scol_{2r}(G)^{\lceil\log_2(r+1)\rceil}.
\]

For fixed~$r$ this gives bounded multiplicity as soon as~$\scol_{2r}(G)$ is bounded.
If we let~$r$ grow, however, the exponent grows with~$r$, so that even on a class of polynomial expansion we obtain only a quasipolynomial bound on the multiplicity.
If we allow a slightly larger radius of~$(2+\delta)r$ for any fixed~$\delta>0$, we can bound the exponent in terms of~$\delta$ alone and hence again obtain polynomial multiplicity.

\paragraph{Neighborhood separators and Hall ratios.}
Finally, in Appendix~\ref{app:separators} we give a new characterization of bounded and polynomial expansion in terms of neighborhood separators and projections.
In showing why we need the bound on the projections, we obtain a negative answer to a question of Dvo\v r\'ak, Ossona de Mendez and Wu~\cite[Problem~8 in the arXiv version]{DvorakOssonaWu}.
We construct a subgraph-closed class of graphs of unbounded average degree for which the Hall ratios of all depth-$s$ minors are bounded by a function of~$s$ (see \cref{cor:hall}).

\begin{figure}[H]
\centering
\begin{tikzpicture}[x=1cm,y=1cm,font=\small,line width=.6pt]
  \draw[ink,-{Stealth[length=2mm]}] (0,2.4) -- (12.65,2.4);
  \node[anchor=south west,text=ink] at (0,2.43) {Lower levels, earlier in the order};
  \node[anchor=south east,text=ink] at (12.65,2.43) {Higher levels, later in the order};
  \fill[ink!12] (0,-.55) rectangle (4.2,1.98);
  \fill[sea!8] (4.2,-.55) rectangle (6.3,1.98);
  \fill[ochre!8] (8.4,-.55) rectangle (10.5,1.98);
  \foreach \x/\k in {0/1,2.1/2,4.2/3,6.3/4,8.4/5,10.5/6}{
    \draw[ink!38] (\x,-.55) rectangle ++(2.1,2.53);
    \node[ink] at (\x+1.05,-.89) {Level $\k$};
    \foreach \u in {.4,1.05,1.7}
      \draw[ink!55,fill=white] (\x+\u,.16) circle (.075);
  }
  \node[ink!80,align=center] at (2.1,1.18) [fill=ink!12] {Layers we can remove};
  \draw[ink,densely dashed] (4.2,-.55) -- (4.2,1.98);
  \coordinate (v) at (8.8,.16);
  \coordinate (x) at (10.1,.16);
  \coordinate (y) at (12.2,.16);
  \coordinate (w) at (5.25,.16);
  \draw[sea,very thick] (v) .. controls +(0,.83) and +(0,.83) .. (x)
    .. controls +(0,1.1) and +(0,1.1) .. (y)
    .. controls +(-.35,2.18) and +(0,2.18) .. (w);
  \foreach \u/\col in {v/ochre,x/sea,y/sea,w/sea}{
    \fill[\col] (\u) circle (.104);
    \node[below=2pt,text=ink] at (\u) {$\u$};
  }
\end{tikzpicture}
\caption{The path~$v,x,y,w$ shows that~$v$ strongly~$3$-reaches~$w$, since~$w$ comes before~$v$ and both~$x$ and~$y$ come after~$v$.
Deleting the two layers below the layer of~$w$ leaves this path intact.}
\label{fig:intro-layers}
\end{figure}
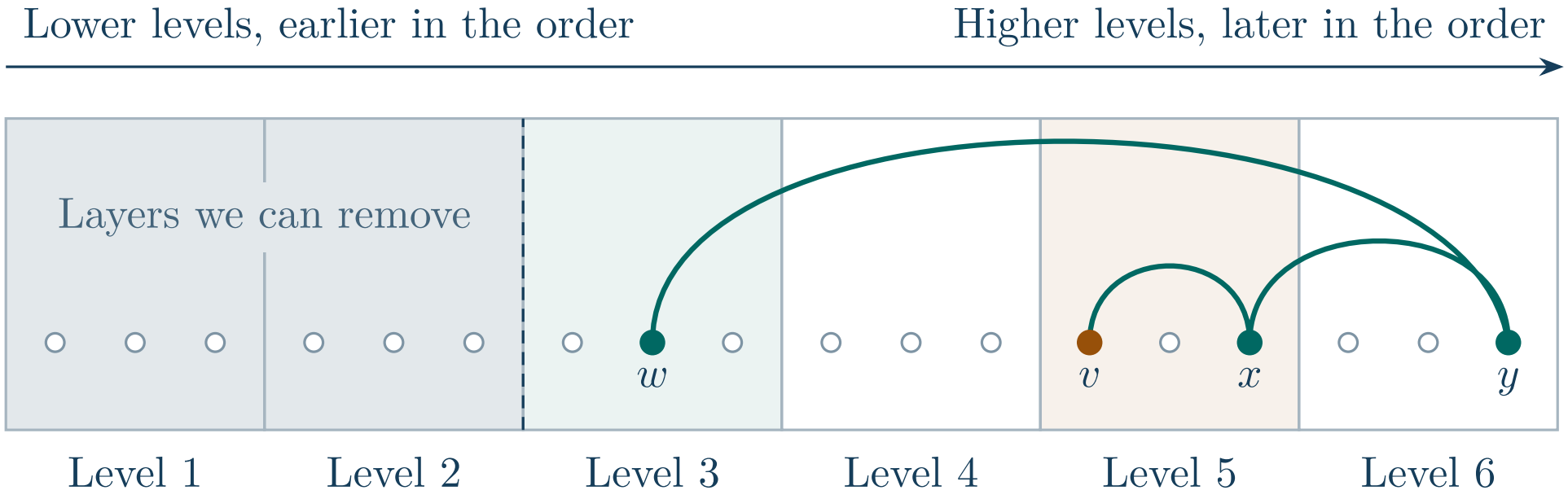

\paragraph{The idea of the proof of \cref{thm:main}.}
Let us briefly explain how we construct the order.
We partition the vertex set of~$G$ into layers and order the vertices layer by layer, starting with the lowest layer.
Within each layer we order the vertices arbitrarily.
Suppose that~$v$ strongly~$r$-reaches~$w$.
Then~$w$ lies either in the same layer as~$v$ or in a lower layer.
As all internal vertices of a path witnessing strong reachability come after~$v$, the path cannot visit any layer below that of~$w$ (see \cref{fig:intro-layers}).
Hence, to count the vertices which~$v$ can strongly~$r$-reach in a given layer, it suffices to remove all lower layers and count the vertices of the given layer in the remaining $r$-neighborhood of~$v$.

Of course, even if we can bound this number for each layer separately, there may still be many layers in which~$v$ can strongly~$r$-reach a vertex.
For this reason, in our construction we use the projection closure of Drange et al.~\cite{DrangeEtAl2016} to find a set~$X$ of vertices preceding~$v$ which contains all lower layers, with the possible exception of a few layers immediately below the layer of~$v$.
The important property of~$X$ is that from~$v$ we can reach only a few vertices of~$X$ by paths of length at most~$r$ which enter~$X$ only at their last vertex.
As all vertices of~$X$ precede~$v$, these are the only paths we have to consider for strong reachability from~$v$ to a vertex of~$X$.

How can we find such a partition into layers?
We start with all vertices at level~$n=|V(G)|$ and in the course of the construction move vertices to lower levels.
Let~$A_i$ be the set of vertices which are currently at level~$i$ or below.
A vertex may enter layer~$i$ from a higher layer and later leave it again when we move it to a lower layer.
Once it has entered~$A_i$, however, it stays in~$A_i$, since we only move vertices down.
Thus layer~$i$ may grow or shrink, while~$A_i$ can only grow.

Consider a level~$i$ and a radius~$r$.
We would like every $r$-neighborhood in~$G-A_{i-1}$ to contain only a few vertices of level~$i$.
In \cref{sec:fragment} we show that for every set~$T$ of vertices, which we call terminals, we can delete at most~$\varepsilon|T|$ vertices from~$G$ so that every $r$-neighborhood in the remaining graph contains only a few terminals.
The bound depends only on~$r$, $\varepsilon$ and~$\nabla_{r-1}(G)$.
It is therefore tempting to take the current set~$A_i$ as our set of terminals and add the resulting deletion set to~$A_{i-1}$.
This would give us the desired bound at level~$i$, and we could turn to level~$i-1$.

However, we may have to come back to level~$i$.
Recall that we also want to count the vertices of many lower layers together.
For this purpose we take all vertices at least~$h_r$ levels below level~$i$, where~$h_r$ is a number to be chosen later, and form their projection closure in the whole graph~$G$.
We want this closure to lie in~$A_i$, so we move every vertex of the closure which is still above level~$i$ down to level~$i$.

\begin{figure}[H]
\centering
\begin{tikzpicture}[x=1cm,y=1cm,font=\small,
  hub/.style={circle,draw=ink,fill=white,minimum size=5.1mm,inner sep=0pt},
  move/.style={ochre,line width=.9pt,-{Stealth[length=1.6mm]}}]
  \node[anchor=east,ink] at (-.08,2.7) {Above $i$};
  \node[anchor=east,ink] at (-.08,1.3) {Level $i$};
  \node[anchor=east,ink] at (-.08,-.14) {Level $i-1$};
  \foreach \stage/\offset/\titletext in {1/0/{(a) First deletion},2/4.15/{(b) Taking a closure},3/8.30/{(c) Another deletion}}{
    \begin{scope}[shift={(\offset,0)}]
      \node[ink] at (1.93,3.54) {\titletext};
      \fill[ink!4] (0,2.14) rectangle (3.86,3.2);
      \fill[sea!9] (0,.43) rectangle (3.86,2.14);
      \fill[ink!9] (0,-.61) rectangle (3.86,.43);
      \draw[ink!40] (0,2.14) -- (3.86,2.14) (0,.43) -- (3.86,.43);
      \foreach \x in {.28,.72,1.16,1.60}{
        \ifnum\stage=1 \draw[ink!75] (.94,.93) -- (\x,1.84); \fi
        \fill[sea] (\x,1.84) circle (.085);
      }
      \ifnum\stage=1
        \node[hub,draw=ochre,fill=ochre!10] at (.94,.93) {$u$};
        \draw[move] (.94,.64) -- (.94,-.15);
      \else
        \node[hub,draw=ink!55,text=ink!65] at (.94,-.14) {$u$};
      \fi
      \foreach \x in {2.26,2.70,3.14,3.58}{
        \ifnum\stage=3
          \draw[ink!75] (2.92,.93) -- (\x,1.84);
          \fill[sea] (\x,1.84) circle (.085);
        \else
          \draw[ink!65] (2.92,.93) -- (\x,2.7);
          \draw[ink,fill=white] (\x,2.7) circle (.085);
        \fi
      }
      \ifnum\stage=2
        \draw[ochre,rounded corners=3pt] (2.06,2.48) rectangle (3.78,2.92);
        \draw[move] (2.07,2.43) -- (2.07,1.75);
      \fi
      \ifnum\stage=3
        \node[hub,draw=ochre,fill=ochre!10] at (2.92,.93) {$v$};
        \draw[move] (2.92,.64) -- (2.92,-.15);
      \else
        \node[hub] at (2.92,.93) {$v$};
      \fi
    \end{scope}
  }
\end{tikzpicture}
\caption{Why we may have to return to level~$i$.
Each group of four dots stands for many neighbors of the corresponding vertex.
In (a) we move~$u$ down to level~$i-1$, so that its edges disappear from~$G-A_{i-1}$.
In (b) a projection closure of vertices further down brings the neighbors of~$v$ to level~$i$.
In (c) the same neighborhood of~$v$ now contains many vertices of level~$i$, and we would like to move~$v$ down as well.}
\label{fig:intro-deletions}
\end{figure}
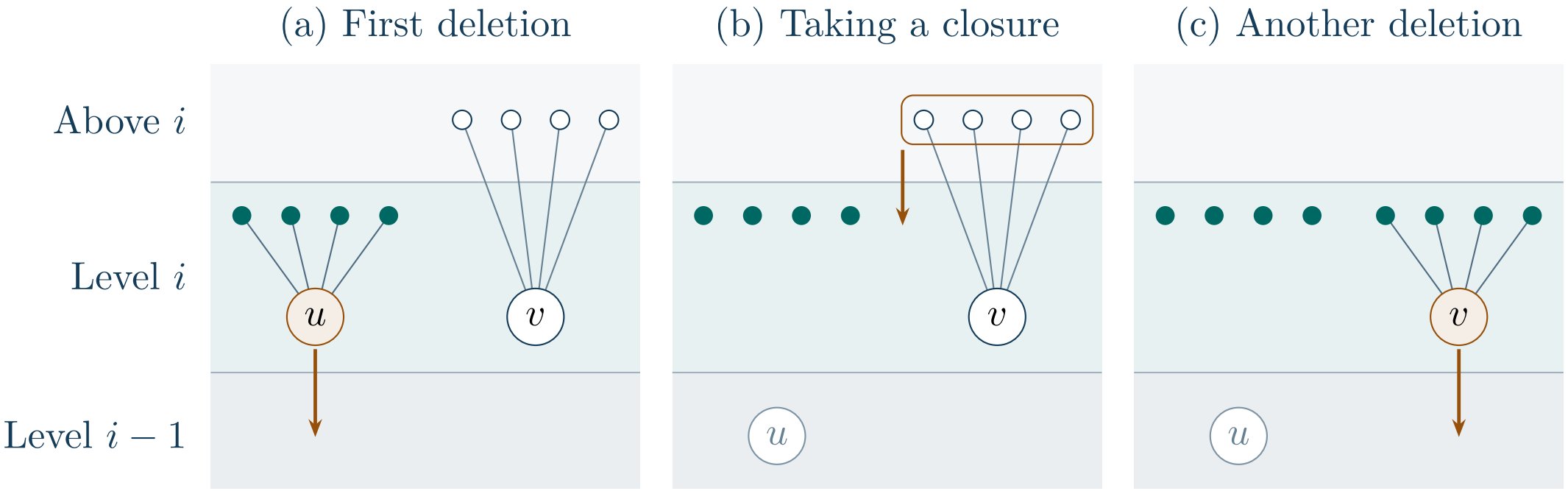

As we continue to move vertices down to satisfy the neighborhood bounds at lower levels, further vertices may enter~$A_{i-h_r}$.
We then have to extend its projection closure, which in turn may bring new vertices into level~$i$.
In \cref{fig:intro-deletions}, for example, we first move~$u$ down to level~$i-1$.
Later the closure brings many neighbors of~$v$ down to level~$i$, so that we have to consider the neighborhood of~$v$ again.
Each time this happens we could find another deletion set of size at most~$\varepsilon|A_i|$, but how can we bound the total number of vertices we move down over all visits to level~$i$?

Our approach in \cref{sec:construction} is to keep track of the paths to the terminals, separately for each level~$i$ and radius~$r$.
Whenever an $r$-neighborhood in~$G-A_{i-1}$ contains too many terminals, we choose paths of length at most~$r$ from its center to a fixed number~$M$ of distinct terminals.
We give each vertex a charge equal to the fraction of these paths which contain it and add it to~$A_{i-1}$ as soon as its total charge reaches one.
When we return to level~$i$, we keep the charges already given to the vertices.

The key observation is that we can bound the number of such steps by considering a single deletion set for the \emph{final} set~$A_i$.
Indeed, as we only move vertices down, every terminal to which we chose a path still belongs to this final set.
We choose the number of paths so that at least half of them must meet the deletion set in every step, for otherwise too many of their endpoints would still lie in one $r$-neighborhood after the deletion.
Thus the vertices of the deletion set receive at least half a unit of charge in each step, even though we do not know this set when we choose the paths.
On the other hand, each vertex receives less than two units in total, since once it belongs to~$A_{i-1}$ we can no longer use it on any of these paths.
As a result, we will show that the number of charging steps for this pair~$(i,r)$ is at most four times the size of the deletion set.

We apply the two rules in any order, taking a projection closure whenever new vertices have to be included and giving charges whenever a neighborhood contains too many terminals.
By choosing~$\varepsilon$ sufficiently small for each radius and allowing sufficiently many levels between the vertices we start with and the level to which we move their closure, we can bound the total number of moves.

To obtain a single order which works for all radii, we apply both rules for all~$1\le r\le n$ to the same layers.
We assign to each radius~$r$ a weight~$w_r>0$ with~$\sum_{r=1}^n w_r\le1$ and choose the parameters for that radius so that we can bound the number of moves made for that radius by a constant times~$w_r n$.
Once neither rule applies for any of these radii, we read the layers from the lowest to the highest.

\section{Counting endpoints in a layered order}\label{sec:layers}

Throughout the paper we assume that every graph has at least one vertex.
In upper bounds we tacitly take both~$\nabla_s(G)$ and~$\widetilde\nabla_s(G)$, as well as all logarithmic factors, to be at least one.
We also take upper bounds~$\Delta$ on the maximum degree to be at least two.
When bounding~$\scol_r(G)$ for a single radius we may assume that~$r\ge2$, since~$\scol_1(G)$ is exactly the degeneracy of~$G$ plus one.
In the construction of a single order for all radii we include radius one, as we cannot choose a separate order for this radius.

Let~$G$ be a graph and fix for the moment an integer~$r\ge1$.
We first make precise which properties of a partition into layers will allow us to bound the strong $r$-coloring number of~$G$.
In particular, once we have found a partition with these properties, we may order the vertices of each layer in an arbitrary way.

Recall that~$N_r^G[v]$ denotes the closed $r$-neighborhood of~$v$ in~$G$.
For a set~$X\subseteq V(G)$ and a vertex~$v\notin X$, the \emph{$r$-projection}~$\Proj_r^G(v,X)$ of~$v$ onto~$X$ is the set of all vertices~$w\in X$ for which there exists a path of length at most~$r$ from~$v$ to~$w$ with all internal vertices outside~$X$.
In other words, we may follow a path of length at most~$r$ from~$v$ and have to stop as soon as we reach a vertex of~$X$.
When the graph is clear from the context, we omit the superscript and simply write~$N_r[v]$ and~$\Proj_r(v,X)$.

\subsection{Which layers can a short path reach?}

We order the vertices by increasing level, so that all vertices of a lower layer come before all vertices of a higher layer.
Let~$n=|V(G)|$.
We start with all vertices at level~$n$ and move vertices to lower levels in the course of the construction.

For~$1\le i\le n$ let~$A_i$ be the set of vertices of level at most~$i$, and let~$\Lambda_i$ be the layer consisting of the vertices of level~$i$.
Thus
\[
  \varnothing=A_0\subseteq A_1\subseteq\cdots\subseteq A_n=V(G)
  \qquad\text{and}\qquad
  \Lambda_i=A_i\setminus A_{i-1}.
\]

For convenience we put~$A_i=\Lambda_i=\varnothing$ for~$i\le0$.
Let~$L$ be any order of the vertices by increasing level.

Our first requirement is that for every~$1\le j\le n$, once we have removed all vertices of level below~$j$, every $r$-neighborhood in the remaining graph contains only a few vertices of~$\Lambda_j$.
More precisely, for a number~$M_r$ to be specified later, we require that
\begin{equation}\label{eq:neighborhood}
  |N_r^{G-A_{j-1}}[v]\cap A_j|< M_r
  \qquad\text{for every }v\notin A_{j-1}.
\end{equation}

Note that this condition is also imposed on vertices~$v$ of level above~$j$.
Assume now that~$v\in\Lambda_i$ strongly~$r$-reaches~$w\in\Lambda_j$ with respect to~$L$.
Then~$j\le i$ and a path witnessing that~$w$ is strongly~$r$-reachable from~$v$ lies entirely in~$G-A_{j-1}$, as all vertices of~$A_{j-1}$ are smaller than~$v$ in~$L$.
Hence by~\eqref{eq:neighborhood} there are fewer than~$M_r$ such vertices~$w$ in each layer~$\Lambda_j$.

In order to bound the total number of vertices that are strongly~$r$-reachable from~$v$, we would like to apply the above argument only to the layers~$\Lambda_i,\ldots,\Lambda_{i-h_r}$, for some positive integer~$h_r$, and count the vertices in all lower layers together.
For this we require that for every~$0\le j<n$ there exists a set~$X_{j,r}$ such that
\begin{equation}\label{eq:bridge}
  A_{j-h_r}\subseteq X_{j,r}\subseteq A_j,
  \qquad
  |\Proj_r(v,X_{j,r})|\le\beta_r
  \quad\text{for every }v\notin X_{j,r}.
\end{equation}

\begin{figure}[htbp]
\centering
\begin{tikzpicture}[x=1cm,y=1cm,font=\small,line width=.6pt]
  \draw[ink,-{Stealth[length=2mm]}] (0,1.64) -- (12.65,1.64);
  \node[anchor=south west,inner sep=2pt,text=ink] at (0,1.69) {Lower levels, earlier in the order};
  \node[anchor=south east,inner sep=2pt,text=ink] at (12.65,1.69) {Higher levels, later in the order};
  \fill[sea!13] (0,.05) rectangle (4.15,1.24);
  \fill[ochre!10] (4.15,.05) rectangle (10.85,1.24);
  \draw[ink] (0,.05) rectangle (12.65,1.24);
  \foreach \x in {4.15,6.35,8.55,10.85} \draw[ink] (\x,.05) -- (\x,1.24);
  \node at (2.075,.86) {$A_{i-3}$};
  \node at (5.25,.86) {$\Lambda_{i-2}$};
  \node at (7.45,.86) {$\Lambda_{i-1}$};
  \node at (9.7,.86) {$\Lambda_i$};
  \node[align=center] at (11.75,.65) {Higher\\levels};
  \foreach \x in {.28,.68,1.08,1.48,1.88,2.28,2.68,3.08,3.48,3.88,4.55,5.25,5.95,6.75,7.45,8.15,9.0,9.7,10.4}
    \draw[draw=ink,fill=white] (\x,.33) circle (.078);
  \foreach \x in {.28,.68,1.08,1.48,1.88,2.28,2.68,3.08,3.48,3.88,4.55,5.95,7.45}
    \fill[sea] (\x,.33) circle (.087);
  \fill[ochre] (9.7,.33) circle (.096);
  \node[text=ochre,anchor=west,inner sep=1pt] at (9.84,.35) {$v$};
  \draw[decorate,decoration={brace,mirror,amplitude=4pt},sea] (0,-.07) -- (4.15,-.07);
  \draw[decorate,decoration={brace,mirror,amplitude=4pt},ochre] (4.22,-.07) -- (10.85,-.07);
  \node[sea] at (2.075,-.59) {At most $\beta_r$ in total};
  \node[ochre] at (7.535,-.59) {Fewer than $M_r$ in each layer};
\end{tikzpicture}
\caption{Counting from~$v$ when~$h_r=2$.
The green vertices form~$X_{i-1,r}$.
This set contains all of~$A_{i-3}$ and can also contain vertices of the next two layers.
As all green vertices precede~$v$, a path witnessing strong reachability from~$v$ can contain a green vertex only as its last vertex.}
\label{fig:layers}
\end{figure}
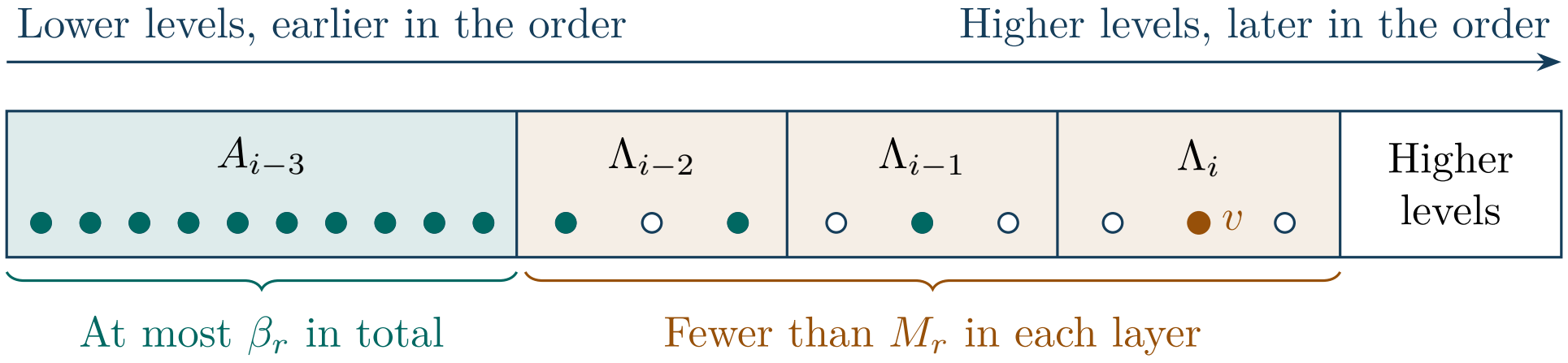

For~$j=0$ we simply take~$X_{0,r}=\varnothing$.
To see why this suffices, consider the set~$X_{i-1,r}$ for our vertex~$v\in\Lambda_i$.
As~$X_{i-1,r}\subseteq A_{i-1}$, every vertex of~$X_{i-1,r}$ is smaller than~$v$ in~$L$.
Hence a path witnessing strong reachability from~$v$ can meet~$X_{i-1,r}$ only in its last vertex.
Now~$X_{i-1,r}$ contains all vertices of level at most~$i-1-h_r$, and consequently at most~$\beta_r$ vertices of all these levels together are strongly~$r$-reachable from~$v$ (see \cref{fig:layers}).

\Needspace{8\baselineskip}
Altogether we have counted at most~$(h_r+1)M_r+\beta_r$ vertices, including~$v$ itself, which proves the following lemma.

\begin{lemma}\label{lem:read}
If~\eqref{eq:neighborhood} and~\eqref{eq:bridge} hold at radius~$r$, then every order~$L$ by increasing level satisfies
\[
    \scol_r(G,L)\le (h_r+1)M_r+\beta_r.
\]
\end{lemma}

\subsection{Growing a projection closure}\label{sec:closure}

Let us explain why we allow a difference of~$h_r$ levels between the two sets~$A_{j-h_r}$ and~$A_j$ in~\eqref{eq:bridge}.
Starting with~$A_{j-h_r}$, we can use the projection closure of Drange et al.~\cite[Lemma~2.2]{DrangeEtAl2016} to obtain a set onto which every vertex outside the set has a small $r$-projection.
This closure may, however, be considerably larger than the set~$A_{j-h_r}$ of vertices we started with.
We will choose~$h_r$ large enough so that we can afford to add all these vertices to~$A_j$.

We call the vertices we start with the \emph{seeds} of the closure.
In our application the set of seeds may grow in the course of the construction.
As our formulation therefore differs slightly from that of Drange et al., we include the short proof for completeness.

\begin{lemma}\label{lem:closure}
Let~$r\ge1$ be an integer and let~$g_r$ be an integer upper bound on~$\nabla_{r-1}(G)$.
Put
\[
  \xi_r=2g_r,\qquad
  m_r=1+(r-1)\xi_r,\qquad
  D_r=1+m_r,\qquad
  \beta_r=\xi_r m_r .
\]
Suppose that we are given the seeds one at a time and let~$T$ denote the set of seeds given so far.
Starting with~$T=X=\varnothing$, we can construct a set~$X\subseteq V(G)$ as follows.
Whenever a new seed is added to~$T$, we can add vertices to~$X$ without removing any of its current vertices so that
\[
  T\subseteq X,\qquad |X|\le D_r|T|
  \quad\text{and}\quad
  |\Proj_r(v,X)|\le\beta_r\quad\text{for every }v\notin X.
\]
The next seed may be chosen after we have seen the resulting set~$X$.
\end{lemma}

\begin{proof}
Following Drange et al., we keep a partition of~$X$ into sets which we call blocks.
Initially~$X=\varnothing$, and whenever we add a seed which does not yet belong to~$X$, we add it to~$X$ as a singleton block.
If the seed already belongs to~$X$, we do not have to do anything.

Let us say that a vertex~$v\notin X$ sees a block if its $r$-projection onto~$X$ contains a vertex of the block.
As long as some vertex~$v$ outside~$X$ sees more than~$\xi_r$ blocks, we choose~$\xi_r$ of these blocks and for each of them a path of length at most~$r$ from~$v$ which first meets~$X$ in this block.
We add to~$X$ as a single new block all vertices of these paths except for their last vertices.
Note that the new block is disjoint from~$X$ and contains at most~$1+(r-1)\xi_r=m_r$ vertices, each of which can be reached from~$v$ in at most~$r-1$ steps within the block.
As we add at least the vertex~$v$ in each step, the procedure eventually stops.
At this point every vertex outside~$X$ sees at most~$\xi_r$ blocks, each of size at most~$m_r$, which proves the desired bound on the projections.

It remains to bound the size of~$X$.
Consider any stage of the construction at which~$X\ne\varnothing$ and assume that so far we have added~$a$ singleton blocks for seeds and~$t$ blocks by the above rule.
Contracting the blocks in~$G[X]$ gives a depth-$(r-1)$ minor of~$G$ with~$a+t$ vertices.
Each of the~$t$ blocks has an edge to each of the~$\xi_r$ blocks which we chose when adding it, and as we count such an edge only when adding the second of its two blocks, all these edges are distinct.
Hence
\[
  2g_rt=\xi_r t\le g_r(a+t),
\]
which implies that~$t\le a$ and therefore~$|X|\le a+m_rt\le D_r|T|$.
Note that in this argument we counted all blocks added since the beginning of the construction, independently of when the seeds were added.
\end{proof}

We call the set~$X$ constructed in \cref{lem:closure} an \emph{$r$-closure} of~$T$.
For each pair~$(j,r)$ we will keep a separate $r$-closure~$X_{j,r}$ of~$A_{j-h_r}$ and add its vertices to~$A_j$.
In particular, we do not require the closures themselves to be nested.

\section{Few terminals in every remaining neighborhood}\label{sec:fragment}

We now turn to the first of the two conditions of \cref{sec:layers}.
Assume that we have already chosen the set~$A_i$ and that we want to find a small set~$A_{i-1}$ such that after its removal every $r$-neighborhood contains only a few vertices of~$A_i$.
For the moment we consider an arbitrary but fixed set~$T$ of vertices, which we call terminals.
Note that we want to bound the number of vertices we have to delete in terms of~$|T|$, which may be much smaller than the number of vertices of~$G$.
We are free to delete also vertices which do not belong to~$T$.

Throughout this section we fix an integer~$r\ge1$ and an integer~$g_r\ge\nabla_{r-1}(G)$, and for ease of notation write~$D=D_r$ and~$\beta=\beta_r$ for the bounds of \cref{lem:closure}.
The idea is to sample each terminal independently with a small probability and to delete an $r$-closure~$X$ of the sample.
Clearly, the $r$-neighborhood of any vertex in~$G-X$ does not contain a sampled terminal.
Now for any fixed set of sufficiently many terminals it is very unlikely that we choose none of them.
The difficulty is of course that the set of terminals which remain in the $r$-neighborhood of a vertex depends on the sample itself.

\subsection{Which sets of terminals do we have to consider?}

Let~$z\notin X$ and let~$P=\Proj_r(z,X)$.
Observe that
\begin{equation}\label{eq:first}
   N_r^{G-X}[z]=N_r^{G-P}[z].
\end{equation}

Indeed, as~$P\subseteq X$, the inclusion from left to right is immediate.
For the other inclusion, note that if a path of length at most~$r$ starting at~$z$ meets~$X$, then the first vertex of~$X$ on this path belongs to~$P$.
Hence, as far as the $r$-neighborhood of~$z$ is concerned, deleting the whole set~$X$ has the same effect as deleting only the vertices of~$P=\Proj_r(z,X)$.
Since~$X$ is an $r$-closure, we have~$|P|\le\beta$.

As the sample varies, there may still be many different sets~$P$.
The following simple observation allows us to fix, before we choose the sample, a small family of sets of terminals such that whenever at least~$t$ terminals remain in the $r$-neighborhood of~$z$, one of the sets of the family is contained in this neighborhood.

\begin{lemma}\label{lem:tests}
Let~$T\subseteq V(G)$, let~$z\in V(G)$ and let~$\beta,t$ be positive integers.
There exists a family~$\mathcal F_z$ of at most~$(1+rt)^\beta$ sets of~$t$ terminals each with the following property.
For every set~$P\subseteq V(G)\setminus\{z\}$ of size at most~$\beta$, if~$N_r^{G-P}[z]$ contains at least~$t$ terminals, then it contains a member of~$\mathcal F_z$.
\end{lemma}

\begin{figure}[H]
\centering
\begin{tikzpicture}[font=\small,line width=.65pt,
  vertex/.style={circle,draw=ink,fill=white,minimum size=5.6mm,inner sep=0pt},
  pair/.style={vertex,draw=sea,fill=sea!18,very thick},
  gone/.style={vertex,draw=ochre,dashed,text=ochre}]
  \node[fill=ink!5,rounded corners=2pt,inner sep=5pt] at (4.65,3.54)
    {$\mathcal F_z=\bigl\{\{u_1,u_2\},\ \{u_3,u_4\},\ \{u_2,u_3\},\ \{u_1,u_3\}\bigr\}$};
  \foreach \k/\dx/\deleted/\survives in {0/0/{\varnothing}/{u_1,u_2},1/4.65/{\{x\}}/{u_3,u_4},2/9.3/{\{u_1\}}/{u_2,u_3}}{
    \begin{scope}[xshift=\dx cm]
      \node[ink] at (0,2.77) {$P=\deleted$};
      \node[vertex] (z) at (0,0) {$z$};
      \node[vertex] (y) at (.88,.98) {$y$};
      \ifnum\k=1
        \node[gone] (x) at (-.88,.98) {$x$};
        \node[vertex,draw=ink!35,text=ink!55] (a) at (-1.5,1.98) {$u_1$};
        \node[vertex,draw=ink!35,text=ink!55] (b) at (-.5,1.98) {$u_2$};
      \else
        \node[vertex] (x) at (-.88,.98) {$x$};
        \node[pair] (b) at (-.5,1.98) {$u_2$};
        \draw[sea,thick] (z) -- (x) -- (b);
        \ifnum\k=0
          \node[pair] (a) at (-1.5,1.98) {$u_1$};
          \draw[sea,thick] (x) -- (a);
        \else
          \node[gone] (a) at (-1.5,1.98) {$u_1$};
        \fi
      \fi
      \ifnum\k=0
        \node[vertex] (c) at (.5,1.98) {$u_3$};
        \draw[ink] (z) -- (y) -- (c);
      \else
        \node[pair] (c) at (.5,1.98) {$u_3$};
        \draw[sea,thick] (z) -- (y) -- (c);
      \fi
      \ifnum\k=1
        \node[pair] (d) at (1.5,1.98) {$u_4$};
        \draw[sea,thick] (y) -- (d);
      \else
        \node[vertex] (d) at (1.5,1.98) {$u_4$};
        \draw[ink] (y) -- (d);
      \fi
      \node[sea] at (0,-.68) {$\{\survives\}\subseteq N_2^{G-P}[z]$};
    \end{scope}
  }
\end{tikzpicture}
\caption{One family~$\mathcal F_z$ for all choices of~$P$ with~$|P|\le1$ and~$z\notin P$, where~$r=t=2$ and~$T=\{u_1,u_2,u_3,u_4\}$.
The dashed circle marks the deleted vertex, and the two green terminals form a pair from~$\mathcal F_z$ that is still in the $2$-neighborhood of~$z$.
If we delete~$u_2$, the fourth pair works, and if we delete~$y$, $u_3$ or~$u_4$, the first pair still works.}
\label{fig:terminal-sets}
\end{figure}
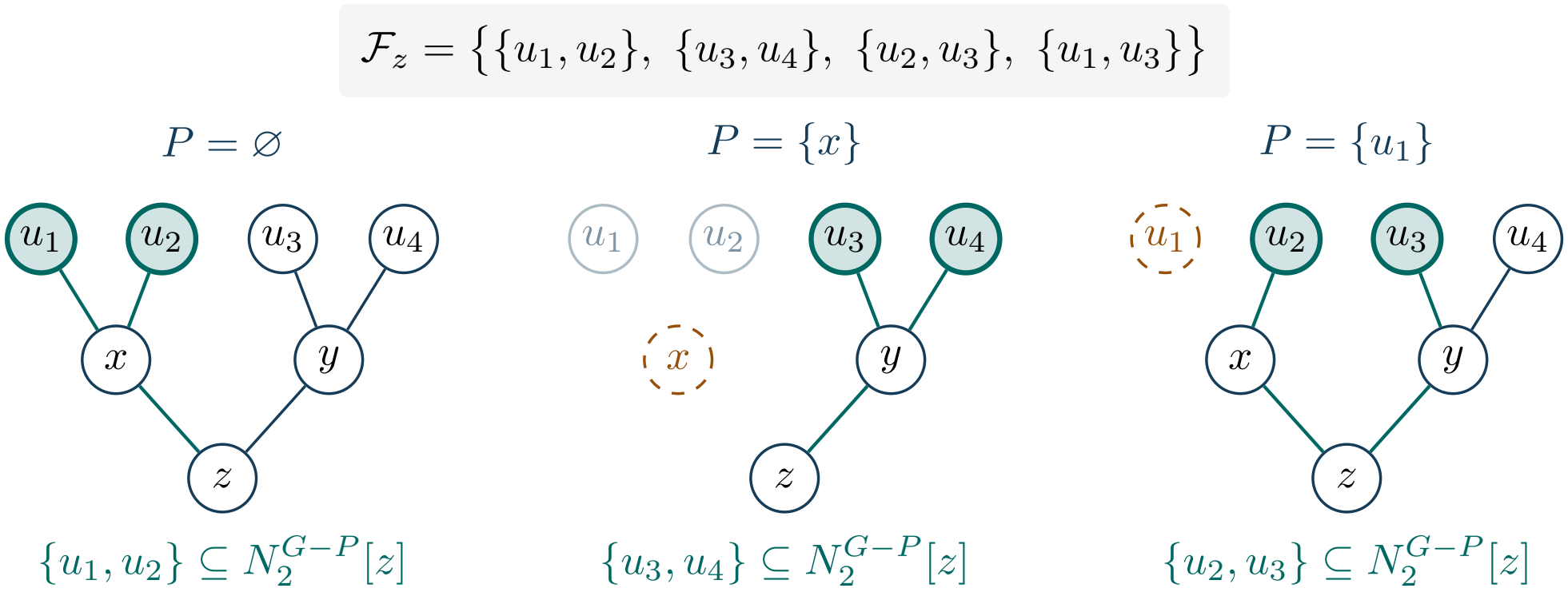

\begin{figure}[H]
\centering
\begin{tikzpicture}[x=1cm,y=1cm,font=\small,line width=.65pt,
  vertex/.style={draw=ink,circle,fill=white,minimum size=5.8mm,inner sep=0pt},
  terminal/.style={vertex,fill=sea!12,draw=sea},
  test/.style={draw=ink,rounded corners=2pt,align=center,inner sep=4pt,minimum width=20mm},
  take/.style={draw=sea,line width=1.15pt}]
  \node[vertex] (z) at (0,0) {$z$};
  \node[vertex] (x) at (-1,1.08) {$x$};
  \node[vertex] (y) at (1,1.08) {$y$};
  \node[terminal] (a) at (-1.6,2.25) {$u_1$};
  \node[terminal] (b) at (-.5,2.25) {$u_2$};
  \node[terminal] (c) at (.5,2.25) {$u_3$};
  \node[terminal] (d) at (1.6,2.25) {$u_4$};
  \draw[take] (z) -- (x) (x) -- (a) (x) -- (b);
  \draw[ink] (z) -- (y) (y) -- (c) (y) -- (d);
  \node[test,fill=sea!6] (root) at (6.6,2.13) {$Q=\varnothing$\\[1pt]\textcolor{sea}{$\{u_1,u_2\}$}};
  \node[test] (fx) at (4,.08) {$Q=\{x\}$\\[1pt]\textcolor{sea}{$\{u_3,u_4\}$}};
  \node[test] (fa) at (6.6,.08) {$Q=\{u_1\}$\\[1pt]\textcolor{sea}{$\{u_2,u_3\}$}};
  \node[test] (fb) at (9.2,.08) {$Q=\{u_2\}$\\[1pt]\textcolor{sea}{$\{u_1,u_3\}$}};
  \foreach \child in {fx,fa,fb} \draw[ink,-{Stealth[length=2mm]}] (root) -- (\child);
\end{tikzpicture}
\caption{The tree constructed in the proof for the graph in \cref{fig:terminal-sets}.
The terminals are~$u_1,u_2,u_3,u_4$.
At the root the two chosen paths go through~$x$ to~$u_1$ and~$u_2$.
Among the deletions that keep~$z$, only deleting~$x$, $u_1$ or~$u_2$ can destroy one of these paths.
The children specify the pair to test in each of these three cases.}
\label{fig:tests}
\end{figure}
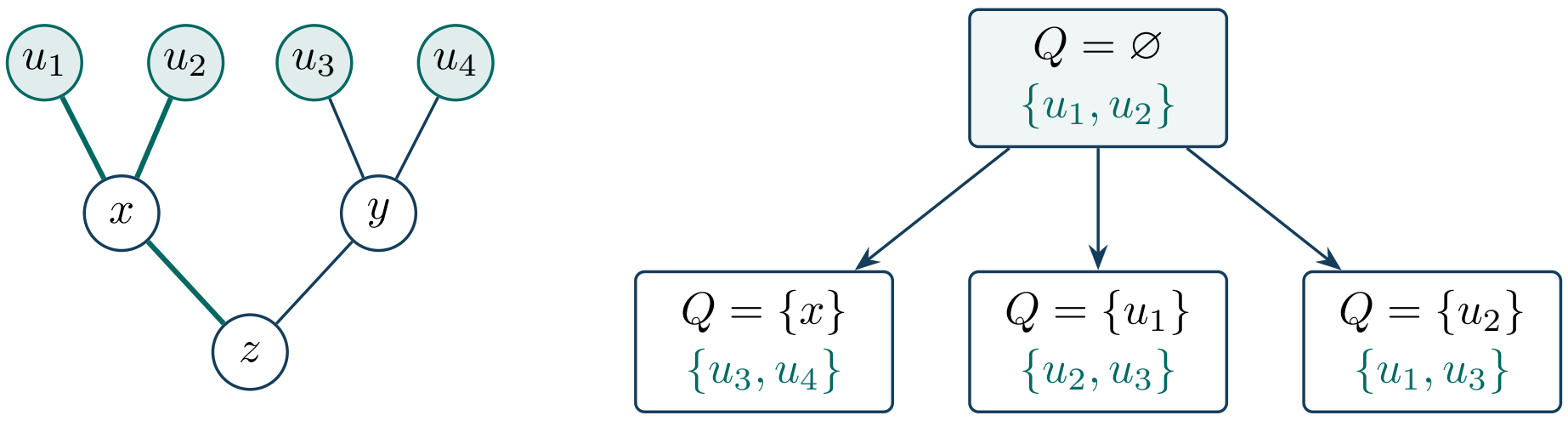

\begin{proof}
We construct a rooted tree in which every node is labeled by the set~$Q$ of vertices which we have deleted so far, starting with~$Q=\varnothing$ at the root (see \cref{fig:tests}).
If~$N_r^{G-Q}[z]$ contains fewer than~$t$ terminals, we stop at this node.
Otherwise we choose~$t$ distinct terminals in~$N_r^{G-Q}[z]$, add the set of these terminals to~$\mathcal F_z$ and choose for each of them a path of length at most~$r$ from~$z$ to the terminal in~$G-Q$.
If~$|Q|<\beta$, then for every vertex~$x$ other than~$z$ on one of the chosen paths, including the terminals themselves, we add a child labeled by~$Q\cup\{x\}$.
As each node has at most~$rt$ children and the depth of the tree is at most~$\beta$, we add at most~$\sum_{j=0}^\beta(rt)^j\le(1+rt)^\beta$ sets to~$\mathcal F_z$.

Now fix a set~$P$ as in the statement and assume that~$N_r^{G-P}[z]$ contains at least~$t$ terminals.
Starting at the root, we follow a path in the tree such that at every node on the path we have~$Q\subseteq P$.
In particular, all terminals of~$N_r^{G-P}[z]$ still belong to~$N_r^{G-Q}[z]$.
If none of the paths chosen at the current node meets~$P$, then the set which we added to~$\mathcal F_z$ at this node is contained in~$N_r^{G-P}[z]$ and we are done.
Otherwise one of the paths contains a vertex~$x\in P\setminus Q$, in which case we continue with the child labeled by~$Q\cup\{x\}$.
Clearly, at the latest when~$Q=P$ none of the chosen paths meets~$P$.
\end{proof}

\subsection{Sampling the terminals}

We would now like to apply the preceding lemma to each vertex~$z$ of~$G$ and delete the vertices for which some set of~$\mathcal F_z$ does not contain a sampled terminal.
Recall, however, that we can afford to delete only a small fraction of~$|T|$ vertices, and that there may be many more vertices than terminals.
We therefore first take an $r$-closure~$Z$ of the set of all terminals and apply the lemma only to the vertices of~$Z$.
For a vertex outside~$Z$ we will then use the fact that its $r$-projection onto~$Z$ has size at most~$\beta$.

\begin{lemma}\label{lem:thin}
Let~$0<\varepsilon<1$ and put
\[
 p=\frac{\varepsilon}{2D},\qquad
 k=\left\lceil\frac{4(\beta+1)}p\right\rceil,\qquad
 t=k\left\lceil\log_2\bigl((r+1)k\bigr)\right\rceil .
\]
For every terminal set~$T\subseteq V(G)$ there is a set~$U\subseteq V(G)$ such that
\[
  |U|\le\varepsilon |T|
  \qquad\text{and}\qquad
  |N_r^{G-U}[v]\cap T|<\beta t
  \quad\text{for every }v\notin U.
\]
\end{lemma}

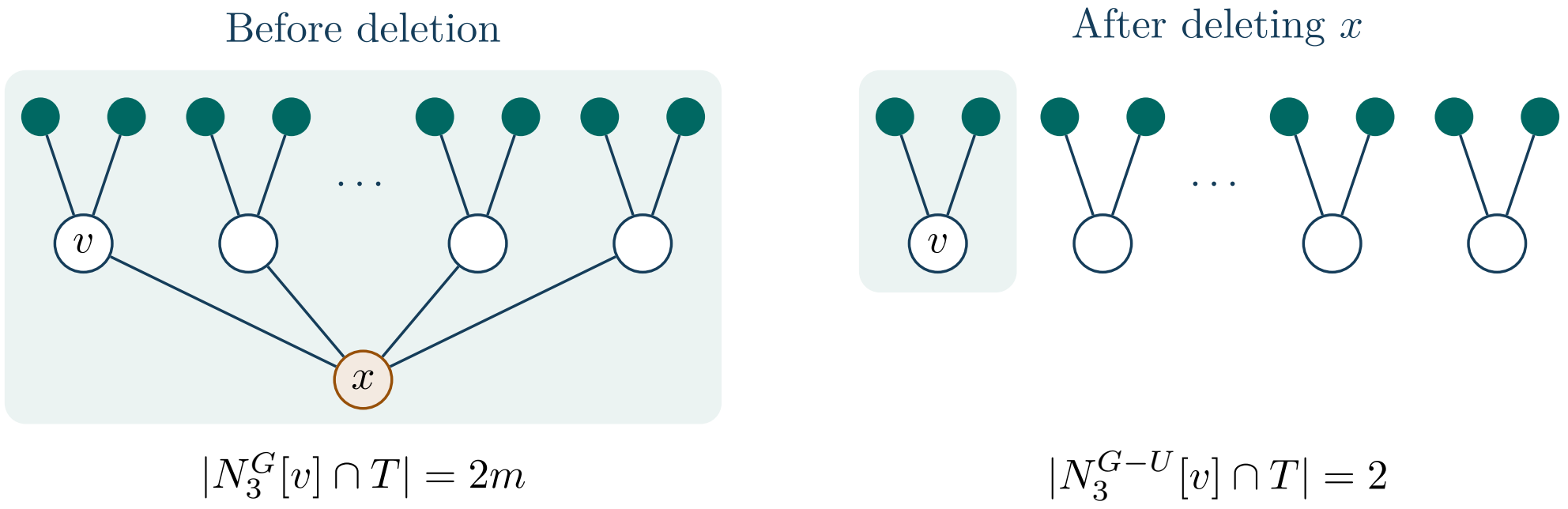
\begin{figure}[H]
\centering
\begin{tikzpicture}[font=\small,line width=.65pt,
  stem/.style={circle,draw=ink,fill=white,minimum size=4.8mm,inner sep=0pt},
  leaf/.style={circle,draw=sea,fill=sea,minimum size=3mm,inner sep=0pt}]
  \foreach \phase/\offset in {0/0,1/7.15}{
    \begin{scope}[xshift=\offset cm]
      \ifnum\phase=0
        \node[ink] at (0,2.95) {Before deletion};
        \fill[sea!8,rounded corners=5pt] (-3,-.37) rectangle (3,2.59);
        \node[stem,draw=ochre,fill=ochre!12] (hub) at (0,0) {$x$};
      \else
        \node[ink] at (0,2.95) {After deleting $x$};
        \fill[sea!8,rounded corners=5pt] (-3,.73) rectangle (-1.68,2.59);
      \fi
      \foreach \j/\pos in {1/-2.34,2/-.96,3/.96,4/2.34}{
        \ifnum\j=1
          \node[stem] (s) at (\pos,1.14) {$v$};
        \else
          \node[stem] (s) at (\pos,1.14) {};
        \fi
        \ifnum\phase=0 \draw[ink] (hub) -- (s); \fi
        \foreach \dx in {-.36,.36}{
          \node[leaf] (t) at (\pos+\dx,2.2) {};
          \draw[ink] (s) -- (t);
        }
      }
      \node[ink] at (0,1.63) {$\cdots$};
      \ifnum\phase=0
        \node at (0,-.8) {$|N_3^G[v]\cap T|=2m$};
      \else
        \node at (0,-.8) {$|N_3^{G-U}[v]\cap T|=2$};
      \fi
    \end{scope}
  }
\end{tikzpicture}
\caption{The green leaves are the terminals and the shaded region is the $3$-neighborhood of~$v$.
Each of the~$m$ neighbors of~$x$ has two terminal neighbors.
Before the deletion, $v$ can reach all~$2m$ terminals in at most three steps.
After deleting the single nonterminal~$x$, every remaining $3$-neighborhood contains exactly two terminals.
For~$U=\{x\}$ we have~$|U|\le\varepsilon|T|$ as soon as~$2m\varepsilon\ge1$.}
\label{fig:thin}
\end{figure}

\Needspace{19\baselineskip}
Before we prove the lemma we want to highlight a close connection with balanced neighborhood separators in nowhere dense classes~\cite{StructuralSparsity,SiebertzSurvey}.
A class~$\Cc$ is nowhere dense if and only if for every integer~$r\ge1$ and every~$\varepsilon>0$ there is a number~$s$ such that for every~$G\in\Cc$ and every set~$T$ of terminals we can delete at most~$s$ vertices so that each remaining $r$-neighborhood contains at most~$\varepsilon|T|$ terminals.
In \cref{lem:thin} we interchange the roles of the two bounds.
We allow ourselves to delete up to~$\varepsilon|T|$ vertices and ask that the number of terminals in each remaining $r$-neighborhood be bounded independently of~$|T|$.
On classes of bounded expansion we can then delete a few more vertices by taking an $r$-closure of the deletion set, so that every remaining vertex also has a small $r$-projection onto the enlarged set.
To stay within our bound of~$\varepsilon|T|$ deletions we simply start with~$\varepsilon/D$ in place of~$\varepsilon$.

If we only want to bound the number of terminals, a very short argument using weak coloring numbers shows that after deleting at most~$\varepsilon|T|$ vertices we can have at most~$\wcol_r(G)^2/\varepsilon$ terminals in each remaining $r$-neighborhood.
However, even on classes of linear expansion the weak coloring numbers can grow superpolynomially in~$r$~\cite{GroheEtAlColoringCovering}, and for our proof we need a bound which is polynomial in~$r$, $\nabla_{r-1}(G)$ and~$1/\varepsilon$.
It turns out that by bounding both the number of terminals in each remaining $r$-neighborhood and the size of the $r$-projections onto the deletion set, we obtain a new characterization of classes of bounded expansion.
In order not to interrupt the proof we discuss this characterization and give the short proof using weak coloring numbers in Appendix~\ref{app:separators}.

\begin{proof}[Proof of \cref{lem:thin}]
Let~$Z$ be an $r$-closure of~$T$ and for each~$z\in Z$ fix a family~$\mathcal F_z$ as in \cref{lem:tests}.
Let~$S$ be the set obtained by choosing each terminal independently with probability~$p$.
We call a vertex~$z\in Z$ bad if there is a set in~$\mathcal F_z$ which is disjoint from~$S$.
By the union bound we have
\[
   \Pr(z\text{ is bad})\le (1+rt)^\beta(1-p)^t
                         \le (1+rt)^\beta e^{-pt}\le p.
\]

To see the last inequality, put~$y=(r+1)k$.
As~$\lceil\log_2 y\rceil\le y$, we have~$1+rt\le y^2$, and by the choice of~$k$ and~$t$ we have~$pt\ge4(\beta+1)\ln y$.
Hence the expression is at most~$y^{-2\beta-4}\le p$, where we used that~$y\ge1/p$.

Let now~$X$ be an $r$-closure of~$S$ in~$G$ and let~$U$ be the union of~$X$ and the set of all bad vertices of~$Z$.
Note that even though~$S\subseteq T$, we do not assume that~$X\subseteq Z$.
By \cref{lem:closure} and linearity of expectation we have
\[
  \mathbb E|U|\le D\mathbb E|S|+p|Z|
       \le 2Dp|T|=\varepsilon|T|.
\]
We fix a choice of~$S$ for which~$|U|\le\varepsilon|T|$ and show that~$U$ has the desired property.

Consider first a vertex~$z\in Z\setminus U$ and let~$P=\Proj_r(z,X)$.
As~$X$ is an $r$-closure of~$S$, we have~$|P|\le \beta$, and by~\eqref{eq:first} the set~$N_r^{G-P}[z]=N_r^{G-X}[z]$ is disjoint from~$S$.
If this set contained at least~$t$ terminals, then by \cref{lem:tests} it would contain a member of~$\mathcal F_z$, contradicting the fact that~$z$ is not bad.
Hence also~$N_r^{G-U}[z]$ contains fewer than~$t$ terminals.

Finally, let~$v\notin U\cup Z$ and consider a path of length at most~$r$ from~$v$ to a terminal in~$G-U$.
As~$T\subseteq Z$, there is a first vertex~$z$ of~$Z$ on this path, and clearly~$z\in\Proj_r^G(v,Z)\setminus U$.
There are at most~$\beta$ choices for~$z$, and for each such choice the terminal belongs to~$N_r^{G-U}[z]$, which, as we have just proved, contains fewer than~$t$ terminals.
This proves the lemma.
\end{proof}

\section{Constructing one order for all radii}\label{sec:construction}

We are now ready to construct the sets~$A_i$ of \cref{sec:layers}.
Recall that for every~$i$ and every radius~$r$ we want to bound the number of vertices of~$A_i$ in any $r$-neighborhood in~$G-A_{i-1}$.
By \cref{lem:thin} we could simply take~$A_i$ as our set of terminals and add the resulting deletion set to~$A_{i-1}$.
However, when we later add vertices to~$A_i$, for example when taking a projection closure, we may again have an $r$-neighborhood containing too many terminals.
If we apply the lemma again, we may have to add a small fraction of~$|A_i|$ vertices to~$A_{i-1}$ each time, and it is not clear how to bound the total number of vertices added in this way.

\subsection{When the terminal set grows}\label{sec:charging}

Let us first consider this problem independently of the construction of the layers.
Let~$T$ be a set of terminals and let~$B$ be the set of vertices that we have already deleted.
We allow both~$T$ and~$B$ to grow by arbitrary insertions and, in addition, we will add vertices to~$B$ whenever an $r$-neighborhood in~$G-B$ contains too many terminals.
Of course, we can only hope to bound the number of vertices that we add to~$B$ ourselves.
The important point is that we can bound this number in terms of the size of~$T$ at the end of the procedure.

Fix~$0<\varepsilon<1$ and let~$M=2\beta t$, where~$\beta$ and~$t$ are as in \cref{lem:thin} for the given radius~$r$.
Initially we give every vertex charge zero, and whenever there is a vertex~$v\notin B$ such that~$N_r^{G-B}[v]$ contains at least~$M$ terminals, we may perform the following \emph{charging step}.
\begin{enumerate}[label=\textup{(\arabic*)},itemsep=2pt,topsep=4pt]
\item Choose~$M$ distinct such terminals and a path in~$G-B$ of length at most~$r$ from~$v$ to each.
\item For each path add~$1/M$ to the charge of every vertex on it, including both endpoints.
\item Add to~$B$ every vertex outside~$B$ whose charge has reached or exceeded one.
\end{enumerate}

Note that all~$M$ paths contain~$v$, also in the case that~$v$ itself is one of the chosen terminals and we use a path of length zero.
Hence we always add at least~$v$ to~$B$.
For all other vertices we keep the charge which they have received so far, also when new vertices are added to~$T$ or~$B$ between two charging steps.

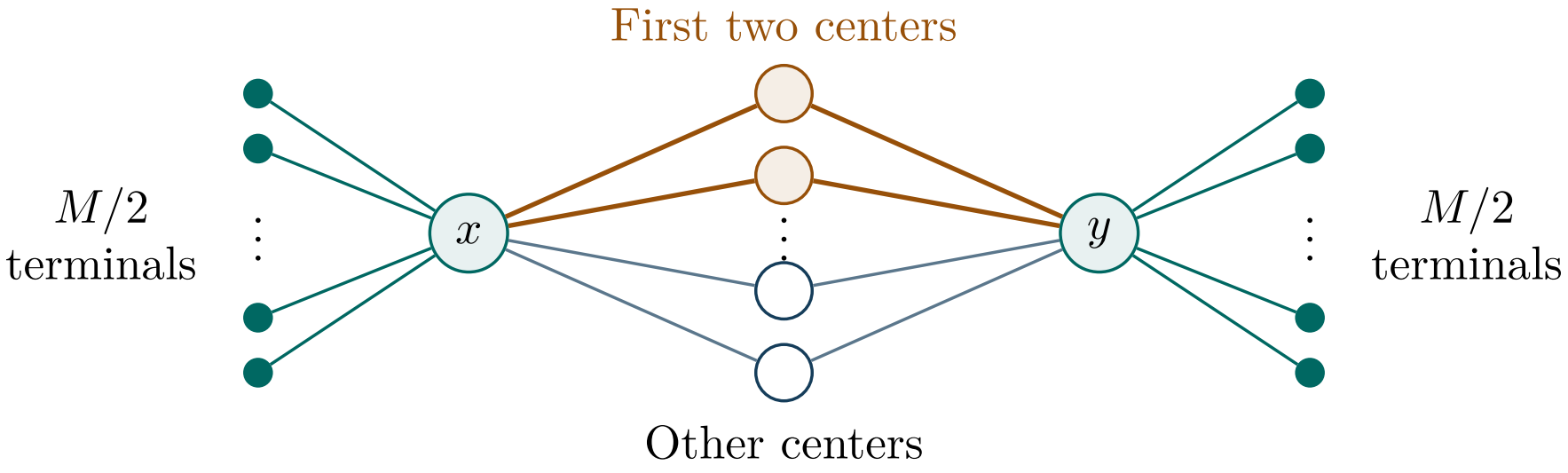
\begin{figure}[H]
\centering
\begin{tikzpicture}[x=1cm,y=1cm,font=\small,line width=.65pt,
    hub/.style={draw=sea,fill=sea!9,circle,minimum size=5.8mm,inner sep=0pt},
    terminal/.style={draw=sea,fill=sea,circle,inner sep=2pt},
    centerpoint/.style={draw=ink,circle,fill=white,minimum size=4.2mm,inner sep=0pt}]
  {
    \node[hub] (a) at (-2.35,0) {$x$};
    \node[hub] (b) at (2.35,0) {$y$};
    \foreach \h/\dir/\mark in {a/-1/L,b/1/R}{
      \foreach \i/\y in {1/1.04,2/.63,3/-.63,4/-1.04}{
        \node[terminal] (\mark\i) at ({3.92*\dir},\y) {};
        \draw[sea] (\h) -- (\mark\i);
      }
      \node at ({3.92*\dir},.06) {$\vdots$};
      \node[align=center] at ({5.09*\dir},0) {$M/2$\\terminals};
    }
  }
  \node[centerpoint,draw=ochre,fill=ochre!10] (u) at (0,1.04) {};
  \node[centerpoint,draw=ochre,fill=ochre!10] (v) at (0,.43) {};
  \node[centerpoint] (w) at (0,-.43) {};
  \node[centerpoint] (x) at (0,-1.04) {};
  \node at (0,.06) {$\vdots$};
  \foreach \h in {a,b}{
    \draw[ink!70] (\h) -- (w) (\h) -- (x);
    \draw[ochre,line width=1pt] (\h) -- (u) (\h) -- (v);
  }
  \node[above=1pt,text=ochre] at (u.north) {First two centers};
  \node[below=1pt] at (x.south) {Other centers};
\end{tikzpicture}
\caption{Two charging steps at radius two.
Each center has neighbors~$x$ and~$y$, each of which is adjacent to~$M/2$ terminals.
The first step puts its center in~$B$ and gives~$x$ and~$y$ half a unit each.
The second step puts its center and both~$x$ and~$y$ in~$B$.
All the remaining centers are now isolated.}
\label{fig:charges}
\end{figure}

To see why we also give a charge to the internal vertices of the paths, consider the example in \cref{fig:charges}.
Here we may have arbitrarily many vertices which can reach the same~$M$ terminals in two steps, and deleting any one of these vertices does not help us at all for the other vertices.
However, as half of the paths go through~$x$ and the other half go through~$y$, already after two steps both~$x$ and~$y$ belong to~$B$.

\Needspace{14\baselineskip}

\begin{lemma}\label{lem:charging}
At the end of any finite sequence of these steps and arbitrary insertions into~$T$ and~$B$, the number of vertices added to~$B$ by the charging steps alone is at most
\[
  4(r+1)\varepsilon |T|,
\]
where~$T$ is the terminal set at the end of the sequence.
\end{lemma}

\begin{proof}
Let~$T$ be the set of terminals at the end of the sequence and apply \cref{lem:thin} to this set.
We obtain a set~$U$ of at most~$\varepsilon|T|$ vertices such that every $r$-neighborhood in~$G-U$ contains fewer than~$\beta t=M/2$ terminals.

Consider now any one of the charging steps, say at a vertex~$v$.
We claim that at least half of the paths chosen in this step meet~$U$.
This is clear if~$v\in U$, so assume that~$v\notin U$.
As we never remove vertices from~$T$, the last vertices of all paths chosen in this step still belong to~$T$.
In particular, the paths which do not meet~$U$ end at distinct terminals in~$N_r^{G-U}[v]$, and by the choice of~$U$ there are fewer than~$M/2$ such terminals.
Hence in each charging step we have given at least half a unit of charge to vertices of~$U$.

On the other hand, a vertex receives at most one unit of charge in a single step, and as soon as its charge is at least one it belongs to~$B$ and will not receive any further charge.
Hence every vertex receives in total less than two units of charge.
If we have performed~$q$ charging steps, we conclude that~$q/2\le2|U|$.
As we distribute at most~$r+1$ units of charge in each step and every vertex which we add to~$B$ in a charging step has received at least one unit, the number of vertices added in this way is at most
\[
  (r+1)q\le 4(r+1)|U|\le 4(r+1)\varepsilon|T|.\qedhere
\]
\end{proof}

\subsection{Two rules for lowering levels}\label{sec:rules}

Let~$n=|V(G)|$ and let~$1\le r\le n$.
For the moment we assume that for each~$r$ we are given an integer~$g_r\ge\nabla_{r-1}(G)$, and define~$D_r$ and~$\beta_r$ as in \cref{lem:closure}.
We will see at the end of the proof how to get rid of this assumption.

As we want to construct a single order which works for all radii, we have to bound the number of vertices that we move to lower levels for all radii together.
For this reason we assign to each radius~$r$ a weight~$w_r>0$ such that~$\sum_{r=1}^n w_r\le1$.
We will choose the weights at the end of the proof.
For each~$r$ let
\begin{equation}\label{eq:parameters}
  \varepsilon_r=\frac{w_r}{64(r+1)},\qquad
  h_r=\left\lceil\log_2\frac{8D_r}{w_r}\right\rceil,\qquad
  M_r=2\beta_r t_r ,
\end{equation}
where~$t_r$ is the value of~$t$ in \cref{lem:thin} for~$\varepsilon=\varepsilon_r$.
We will use the two bounds
\begin{equation}\label{eq:budget}
   4(r+1)\varepsilon_r=\frac{w_r}{16},
   \qquad 2^{-h_r}D_r\le\frac{w_r}{8}.
\end{equation}

Initially~$A_n=V(G)$ and~$A_j=\varnothing$ for all~$j<n$.
We apply the following two rules in an arbitrary order as long as one of them is applicable.
Whenever we add a vertex to~$A_j$, we also add it to all sets~$A_i$ with~$j<i\le n$, so that its level is now at most~$j$.

\paragraph{The neighborhood rule.}
For each~$2\le i\le n$ and each~$r$ we apply the procedure of \cref{sec:charging} with~$T=A_i$, $B=A_{i-1}$ and~$M=M_r$.
More precisely, if for some~$v\notin A_{i-1}$ the set~$N_r^{G-A_{i-1}}[v]$ contains at least~$M_r$ vertices of~$A_i$, we perform a charging step at~$v$.
In this step we may also add vertices to~$A_{i-1}$ which previously did not belong to~$A_i$.
We keep the charges separately for each pair~$(i,r)$.
From the point of view of this pair, all additions to~$A_i$ and~$A_{i-1}$ made for other pairs or by the next rule are simply arbitrary insertions as allowed in \cref{lem:charging}.

\paragraph{The closure rule.}
For each~$1\le j<n$ and each~$r$ we start with~$X_{j,r}=\varnothing$.
If~$A_{j-h_r}$ contains a vertex which does not yet belong to~$X_{j,r}$, we take all vertices of~$A_{j-h_r}$ as seeds and continue the construction of the $r$-closure~$X_{j,r}$ as in \cref{lem:closure}, keeping all blocks which we have already constructed.
We then add all vertices of~$X_{j,r}$ to~$A_j$.
Let us stress that we always compute the closure in the whole graph~$G$.

\subsection{Why the construction stops}\label{sec:termination}

Adding vertices to~$A_{i-1}$ by the neighborhood rule may force us to add vertices to sets of larger index by the closure rule, which in turn may make the neighborhood rule applicable again.
To bound the total number of such additions, we count each vertex of~$A_j$ with weight~$2^{n-j}$.
Thus the weight doubles each time we go down one level.
This is where we use the difference of~$h_r$ levels between~$A_{j-h_r}$ and~$A_j$, as each vertex of the closure which we add to~$A_j$ is counted with only a fraction~$2^{-h_r}$ of the weight of a seed in~$A_{j-h_r}$.

\begin{lemma}\label{lem:potential}
After every finite sequence of rule applications,
\[
  W=\sum_{i=1}^n2^{n-i} |A_i|\le4n.
\]
The two rules terminate with sets satisfying~\eqref{eq:neighborhood} and~\eqref{eq:bridge} at every radius~$1\le r\le n$.
\end{lemma}

\begin{proof}
Consider any finite sequence of applications of the two rules and let~$x_i=|A_i|$ at the end of the sequence.
Let~$1\le j<n$ and consider a vertex of~$A_j$ which does not belong to~$A_{j-1}$.
As we never remove vertices from any of the sets, this vertex must have been added to~$A_j$ either in a charging step for some pair~$(j+1,r)$ or as a vertex of some closure~$X_{j,r}$.

By \cref{lem:charging} and~\eqref{eq:budget}, for a fixed~$r$ we have added at most~$w_rx_{j+1}/16$ vertices in the first case.
In the second case, all vertices which we have used so far as seeds for~$X_{j,r}$ belong to the current set~$A_{j-h_r}$, and hence by \cref{lem:closure} we have~$|X_{j,r}|\le D_rx_{j-h_r}$.
We conclude that
\begin{equation}\label{eq:account}
  x_j\le x_{j-1}+\sum_{r=1}^n\frac{w_r}{16}x_{j+1}
                     +\sum_{r=1}^n D_rx_{j-h_r}.
\end{equation}

Multiplying by~$2^{n-j}$ and summing over all~$1\le j<n$, the first term on the right hand side contributes at most~$W/2$.
In the second term we count the vertices of~$A_{j+1}$ with twice their weight, while in the last term we count the vertices of~$A_{j-h_r}$ with only a fraction~$2^{-h_r}$ of their weight.
Hence, using~\eqref{eq:budget} and~$\sum_{r=1}^n w_r\le1$, we obtain
\[
  W-n\le \frac{W}{2}
        +\sum_{r=1}^n\frac{w_r}{8}W
        +\sum_{r=1}^n 2^{-h_r}D_r W
        \le \frac{3W}{4},
\]
which proves that~$W\le4n$.

In every charging step we add at least one new vertex to one of the sets and hence strictly increase~$W$.
When applying the closure rule it may happen that all vertices of the enlarged closure~$X_{j,r}$ already belong to~$A_j$.
However, in this case we have still added at least one vertex to~$X_{j,r}$.
As~$X_{j,r}\subseteq A_j$ after each application of the rule and~$A_j\ne\varnothing$ implies~$2^{n-j}\le4n$, also the closure rule can be applied only finitely many times.
Note that we never need to move a vertex below level one, since
\[
  |A_1|\le W/2^{n-1}\le 4n/2^{n-1}\le4<M_r.
\]

Thus~\eqref{eq:neighborhood} holds at level one throughout the construction.
When the construction stops, the neighborhood rule guarantees~\eqref{eq:neighborhood} at all other levels.
Condition~\eqref{eq:bridge} follows from the closure rule and \cref{lem:closure}.
\end{proof}

\subsection{The bound and the algorithm}\label{sec:algorithm}

It remains to choose the weights~$w_r$ in such a way that \cref{lem:read} gives the desired bound and to show how to compute the order without knowing the densities of the shallow minors of~$G$.

\begin{proof}[Proof of \cref{thm:main}]
For every~$r\ge1$ put
\[
   a_r=1+\lfloor\log_2 r\rfloor,\qquad
   w_r=\frac{1}{r a_r(a_r+1)} .
\]

To see that the weights sum to at most one, observe that for each~$a\ge1$ there are~$2^{a-1}$ integers~$r$ with~$2^{a-1}\le r<2^a$, and for each of them we have~$a_r=a$.
Hence the sum of the weights in this interval is at most~$1/(a(a+1))$, and the claim follows from \mbox{$\sum_{a\ge1}1/(a(a+1))=1$}.

Assume first that~$g_r\ge\nabla_{r-1}(G)$ for all~$1\le r\le n$.
For~$1\le r\le n$ write~$u=rg_r$ and~$\ell=\log_2 u$.
The definitions in \cref{lem:closure,lem:thin} and~\eqref{eq:parameters} give
\[
 \begin{aligned}
 D_r&\le 2rg_r, &\qquad \beta_r&\le4rg_r^2,\\
 \varepsilon_r^{-1}&=\oo(r^2\ell^2),&
 p^{-1}=2D_r/\varepsilon_r&=\oo(r^3g_r\ell^2).
 \end{aligned}
\]

It follows that~$k=\oo(r^4g_r^3\ell^2)$ in \cref{lem:thin}.
As both~$\lceil\log_2((r+1)k)\rceil$ and~$h_r$ are bounded by~$\oo(\ell)$, we obtain
\[
  t_r=\oo(r^4g_r^3\ell^3),
  \qquad M_r=\oo(r^5g_r^5\ell^3).
\]
By \cref{lem:potential,lem:read}, ordering by increasing level gives
\begin{equation}\label{eq:width}
  \scol_r(G,L)\le(h_r+1)M_r+\beta_r
       =\oo\bigl(u^5(\log_2 u)^4\bigr)=\oo(u^6).
\end{equation}

Here we used in the last step that~$(\log_2 u)^4=\oo(u)$, and all implicit constants are absolute.

\smallskip\noindent\emph{Finding the order.}
We have so far assumed that we are given upper bounds~$g_r$ on~$\nabla_{r-1}(G)$.
Note, however, that we used these bounds only to estimate the sizes of the closures and the number of vertices added in charging steps.
Both quantities can easily be checked during the construction.

\pagebreak
We start with~$g_r=1$ for every~$r$ and before applying a rule check the corresponding bound.
\begin{itemize}[topsep=3pt,itemsep=3pt]
\item When enlarging~$X_{j,r}$ we check whether the new closure has size at most~$D_r|A_{j-h_r}|$.
\item When performing a charging step for~$(i,r)$ we check whether the total number of vertices added directly to~$A_{i-1}$ in charging steps for this pair, including the current step, is at most~$w_r|A_i|/16$.
Here we take~$A_i$ as it was just before the current step.
\end{itemize}

If one of these bounds is violated, we double~$g_r$ for the corresponding radius~$r$, leave all other values~$g_s$ unchanged and start the whole construction again with the new parameters, setting in particular all charges to zero.

We claim that whenever we double~$g_r$ we have~$g_r<\nabla_{r-1}(G)$ before doubling.
For the first bound this follows immediately from \cref{lem:closure}.
For the second bound we apply \cref{lem:charging} to all charging steps for~$(i,r)$ up to and including the current one, before adding the new vertices of~$A_{i-1}$ also to~$A_i$.
This is possible as the lemma does not require that~$B\subseteq T$ and all terminals used in any of these steps already belong to~$A_i$.
In particular, in neither of the two cases do we need to assume that the bounds for the other radii are correct.

Conversely, as long as both bounds are satisfied, the counting argument of \cref{lem:potential} applies, even if some of the values~$g_r$ are smaller than~$\nabla_{r-1}(G)$.
Hence we either have to start again or we eventually arrive at a point where neither rule is applicable.
In the latter case we have~\eqref{eq:neighborhood} and~\eqref{eq:bridge}, as the bound on the projections follows from the stopping condition in the construction of the closure.
We may therefore apply~\eqref{eq:width} with the current values of~$g_r$.
As~$g_r\le2\nabla_{r-1}(G)$ throughout the algorithm, this gives the desired bound for every~$1\le r\le n$.
For~$r>n$ the claim follows from~$\scol_r(G,L)=\scol_n(G,L)$ and~$\nabla_{n-1}(G)\le\nabla_{r-1}(G)$.

Finally, let us verify that the algorithm runs in polynomial time.
As~$\nabla_{r-1}(G)\le n$, we have to start again at most~$\oo(n\log_2 n)$ times.
In each run we perform at most~$4n$ successful charging steps.
It suffices to consider the indices~$j$ for which~$A_j\ne\varnothing$, of which there are only~$\oo(\log_2 n)$.
Note that we also consider such an index if~$\Lambda_j$ is empty, as we may still have to enlarge~$X_{j,r}$.
For each pair~$(j,r)$ the closure can be enlarged at most~$n$ times.

By breadth-first search we can find the paths required for a charging step and also the blocks which a vertex sees, where in the latter case we stop the search along a path as soon as we reach a vertex of a block.
For each pair~$(i,r)$ we can count the charges in units of~$1/M_r$ using integers, and all parameters have polynomial bit length.
The binary logarithms in the definition of the parameters occur only with integer rounding.
By fixing the order in which we consider the rules and using the input order whenever we have a choice of vertices, we obtain a deterministic algorithm.
In particular, we never have to compute the families of \cref{lem:tests} or choose the random sample of \cref{lem:thin}.
\end{proof}

\section{Consequences for uniform orders}\label{sec:consequences}

Before we turn to neighborhood covers, let us mention a few further consequences of the construction of the order.
Recall that the bound on~$\scol_r(G,L)$ in \cref{thm:main} depends only on~$r$ and the density of the depth-$(r-1)$ minors of~$G$.
As~$\nabla_{r-1}(G)\le\scol_{4r-3}(G)$ by Norin's inequality~\cite{SiebertzProbabilistic}, we can in particular compare the width of our order with the minimum width of an order chosen separately for each radius.
More precisely, for every graph~$G$ we can compute a single order~$L$ such that
\[
  \scol_r(G,L)\le C\bigl(r\scol_{4r-3}(G)\bigr)^6
  \qquad\text{for all integers }r\ge1.
\]
We first show that the order has a slightly stronger property concerning projections, which may be of independent interest.

\subsection{Projections onto initial segments}

Let~$P$ be the set of vertices which are smaller than~$v$ in~$L$.
Clearly, the $r$-projection of~$v$ onto~$P$ consists of exactly the vertices different from~$v$ which are strongly~$r$-reachable from~$v$.
One may now ask whether we can also bound the size of the $r$-projection of~$v$ onto an arbitrary initial segment of~$L$ which does not contain~$v$.
Note that by making the initial segment smaller we may in fact increase the size of the projection.
Consider for example a star and an order in which only one leaf comes after the center.
The last leaf has only the center in its $2$-projection onto its predecessors, while after removing the center from the initial segment all other leaves belong to the projection.

For a fixed order~$L$ consider the maximum of~$|\Proj_r(v,P)|$ over all initial segments~$P$ of~$L$ and all vertices~$v\notin P$.
Drabik, Dumas, M\"ahlmann, Przybyszewski and Toru\'nczyk \mbox{\cite[Definition~5.2]{SeparationWidth}} call the minimum of this number over all orders~$L$ the \emph{radius-$r$ separation-width}~$\operatorname{sw}_r(G)$ of~$G$.
They proved that~$\scol_r(G)\le\operatorname{sw}_r(G)+1\le\scol_{2r-1}(G)$~\cite[Lemma~1.5]{SeparationWidth}.
Hence by applying \cref{thm:main} at radius~$2r-1$ we obtain a bound in terms of~$r$ and~$\nabla_{2r-2}(G)$.
However, by going back to the construction of the order we can again use~$\nabla_{r-1}(G)$.

\begin{corollary}\label{cor:prefix}
The order~$L$ constructed in \cref{thm:main} satisfies
\[
  |\Proj_r(v,P)|\le C\bigl(r\nabla_{r-1}(G)\bigr)^6
\]
for every initial segment~$P$ of~$L$, every~$v\notin P$ and every integer~$r\ge1$.
\end{corollary}

\begin{proof}
It suffices to consider~$r\le n$, as for~$r>n$ the $r$-projection of~$v$ onto~$P$ is the same as its $n$-projection.
We may furthermore assume that~$P\ne\varnothing$ and let~$i$ be the highest level of a vertex of~$P$.
As we have ordered the vertices by increasing level, we have~$A_{i-1}\subseteq P\subseteq A_i$.

Assume that~$w\in\Lambda_j$ belongs to the $r$-projection of~$v$ onto~$P$.
Then~$j\le i$ and a path witnessing that~$w$ belongs to the projection avoids~$A_{j-1}$, as~$A_{j-1}\subseteq P$ and the path meets~$P$ only in~$w$.
Hence by~\eqref{eq:neighborhood} we have fewer than~$M_r$ choices for~$w$ in each of the layers~$\Lambda_i,\ldots,\Lambda_{i-h_r}$.
For the remaining layers, note that~$A_{i-1-h_r}\subseteq X_{i-1,r}\subseteq P$, and hence every vertex of~$A_{i-1-h_r}$ which belongs to the projection onto~$P$ also belongs to the projection onto~$X_{i-1,r}$.
By~\eqref{eq:bridge} there are at most~$\beta_r$ such vertices, and the claim follows from~\eqref{eq:width}.
\end{proof}

\subsection{Several graphs on the same vertex set}

Van den Heuvel and Kierstead~\cite[Theorem~1.7]{UniformOrderings} also considered the problem of finding a common order for several graphs on the same vertex set, where for each graph we are given a radius.
With a small modification of the proof of \cref{thm:main} we can again find an order which works for all radii in all the graphs.
Note that in the following bound on the width of the order in~$G_j$ only the densities of shallow minors of~$G_j$ occur.

\begin{corollary}\label{cor:many}
Let~$G_1,\ldots,G_m$ be graphs on a common vertex set.
There is an order~$L$ of this set such that, for every~$1\le j\le m$ and every integer~$r\ge1$, writing~$u=r\nabla_{r-1}(G_j)$, we have
\[
  \scol_r(G_j,L)\le C' m u^5\bigl(\log_2(mu)\bigr)^4
\]
for an absolute constant~$C'$.
\end{corollary}

\begin{proof}
As before, it suffices to consider radii up to the number of vertices.
We construct a common sequence of sets~$A_i$, but keep the charges and the projection closures separately for each graph and each radius at every level.
For~$G_j$ and radius~$r$ we use the bound~$g_{j,r}=\lceil\nabla_{r-1}(G_j)\rceil$ and assign weight~$w_r/m$ to the pair~$(j,r)$, where~$w_r$ is chosen as in the proof of \cref{thm:main}.

Observe that from the point of view of any one of the graphs, all changes to the sets~$A_i$ made for the other graphs are just further insertions.
Hence \cref{lem:closure,lem:charging} apply as before, and as the sum of the weights over all pairs~$(j,r)$ is at most one, the proof of \cref{lem:potential} goes through without any further changes.
Replacing~$w_r$ by~$w_r/m$ multiplies~$p^{-1}$ in the computation of~\eqref{eq:width} by~$m$.
Bounding each of the logarithmic factors in this computation by~$\oo(\log_2(mu))$ gives the desired bound.
\end{proof}

\subsection{Weak reachability}

Recall that a vertex~$v$ \emph{weakly $r$-reaches} a vertex~$w$ with respect to~$L$ if~$w$ is the smallest vertex on some path of length at most~$r$ between~$v$ and~$w$.
We denote by~$\wcol_r(G,L)$ the maximum number of vertices weakly~$r$-reachable from any one vertex with respect to~$L$ and let~$\wcol_r(G)=\min_L\wcol_r(G,L)$.

By \cref{cor:equivalence}, for every class~$\Cc$ of polynomial expansion there is a polynomial~$Q$ such that every graph~$G\in\Cc$ admits a single order~$L$ with~$\scol_r(G,L)\le Q(r)$ for all~$r\ge1$.
Applying the inequality of Kierstead and Yang~\cite{KiersteadYang} between the weak and strong coloring numbers (see also~\cite{DvorakDomination2013,SiebertzThesis2016}) to this order gives
\[
  \wcol_r(G,L)\le \scol_r(G,L)^r\le Q(r)^r=2^{\oo(r\ln r)},
\]
since~$\ln Q(r)=\oo(\ln r)$.

Here we have only used the bound on the strong coloring number at radius~$r$.
We can do better by using the fact that the same order works for all smaller radii as well.
Dvo\v r\'ak, Pek\'arek, Ueckerdt and Yuditsky~\cite[Observation~2]{DvorakEtAlIntersection} observed that if an order~$L$ satisfies~$\scol_r(G,L)\le c^r$ for some~$c>1$ and every integer~$r\ge1$, then
\[
  \wcol_r(G,L)\le (2c)^r\qquad\text{for every integer }r\ge1.
\]

As we can choose~$c$ so that~$Q(r)\le c^r$ for all~$r\ge1$, we immediately obtain the following corollary.

\begin{corollary}\label{cor:weak}
For every class~$\Cc$ of polynomial expansion there is a constant~$K$ such that each~$G\in\Cc$ admits a vertex order~$L$ with~$\wcol_r(G,L)\le K^r$ for every integer~$r\ge1$.
\end{corollary}

Note that the exponential dependence on~$r$ cannot be avoided in general.
Dvo\v r\'ak et al.~\cite[Lemma~1 and Theorem~4(i)]{DvorakEtAlIntersection} constructed graphs~$F_k$ whose strong coloring numbers are bounded by a common polynomial in the radius, while~$\wcol_{2k}(F_k)\ge 2^{k+1}-1$.
By \cref{cor:equivalence} the class of these graphs has polynomial expansion.

\section{Neighborhood covers from a vertex order}\label{sec:covers}

We now show how to construct an $r$-neighborhood cover of radius at most~$3r-1$ from a given vertex order and how to bound its multiplicity in terms of the strong coloring numbers of this order.

Let us briefly recall how we used the weak coloring numbers in our work with Grohe and Kreutzer~\cite{GroheKreutzerSiebertz2017} to construct $r$-neighborhood covers.
For every vertex~$z$ we put into one cluster all vertices from which~$z$ is weakly~$2r$-reachable.
Clearly, the number of clusters to which a vertex~$x$ belongs is exactly the number of vertices which are weakly~$2r$-reachable from~$x$.
To see that every $r$-neighborhood is padded, let~$z$ be the smallest vertex of~$N_r[y]$ for some vertex~$y$.
Then every vertex~$x\in N_r[y]$ can reach~$z$ via~$y$ in at most~$2r$ steps without leaving~$N_r[y]$, and hence~$z$ is weakly~$2r$-reachable from~$x$.

We can therefore also obtain a cover of the same radius and at most the same multiplicity by keeping only those vertices in the clusters which we used in the above argument.
For every vertex~$y$ we choose the smallest vertex~$z$ of~$N_r[y]$ and put the whole $r$-neighborhood of~$y$ into the cluster of~$z$.
We will now make a small change in this construction and choose~$z$ to be the smallest vertex of~$N_{2r-1}[y]$.
To see the advantage of this choice, fix a vertex~$x$ and observe that for every~$y\in N_r[x]$ the set~$N_{2r-1}[y]$ contains the whole set~$N_{r-1}[x]$.
We will see that it suffices to count the vertices which are strongly reachable from the smallest vertex of this common set in order to bound the number of different centers.

\begin{theorem}\label{thm:order-cover}
Let~$L$ be a vertex order of a graph~$G$ and let~$r\ge1$ be an integer.
One can construct in polynomial time an $r$-neighborhood cover of~$G$ of radius at most~$3r-1$ and multiplicity at most
\[
  2r\,\scol_{4r-2}(G,L)-r .
\]
\end{theorem}

\begin{proof}
For an integer~$s\ge0$ let~$f_s(y)$ denote the smallest vertex of~$N_s[y]$ with respect to~$L$.
For each vertex~$y$ we choose~$z=f_{2r-1}(y)$ as its center and fix a shortest path~$P_y$ from~$y$ to~$z$.
As~$z$ may now lie outside~$N_r[y]$, we also add the vertices of~$P_y$ to the cluster of~$z$.
More precisely, for each vertex~$z$ which is chosen as a center we let
\[
  C_z=\bigcup_{y\,:\,f_{2r-1}(y)=z}\bigl(N_r[y]\cup V(P_y)\bigr).
\]
Clearly, every $r$-neighborhood is padded by one of the clusters.
Furthermore, from every vertex of~$N_r[y]$ we can first reach~$y$ in at most~$r$ steps within~$N_r[y]$ and then follow~$P_y$ to~$z$ in at most~$2r-1$ steps.
Hence~$G[C_z]$ is connected and has radius at most~$3r-1$.

The following simple observation will be useful in order to count the clusters containing a fixed vertex.
Assume that after~$i$ steps on the path~$P_y$ from~$y$ to~$z$ we reach the vertex~$w$.
Then
\begin{equation}\label{eq:recover-center}
  z=f_{2r-1-i}(w).
\end{equation}

Indeed, the set~$N_{2r-1-i}[w]$ is a subset of~$N_{2r-1}[y]$ and still contains~$z$.
In particular, if we know~$w$ and~$i$, then we also know~$z$, even though we may not know~$y$.

Fix now a vertex~$x$ and let~$a=f_{r-1}(x)$.
We first count the centers~$z$ chosen by vertices~$y\in N_r[x]$.
As~$\operatorname{dist}_G(y,a)\le r+(r-1)$, we have~$z\le_L a$ for every such choice.
Assume that~$z<_L a$ and let~$w$ be the first vertex on~$P_y$ which is smaller than~$a$, where possibly~$w=y$.
We claim that~$w$ is strongly~$(4r-2)$-reachable from~$a$.

To see this, follow a shortest path from~$a$ to~$x$, then a shortest path from~$x$ to~$y$ and finally the path~$P_y$ up to~$w$ (see \cref{fig:cover-path}).
All vertices on the first two paths, with the possible exception of~$y$, belong to~$N_{r-1}[x]$ and hence none of them is smaller than~$a$.
By the choice of~$w$ it follows that~$w$ is the first vertex on the resulting walk which is smaller than~$a$.
Deleting repetitions gives a path of length at most~$(r-1)+r+(2r-1)=4r-2$ with all internal vertices larger than~$a$, as claimed.

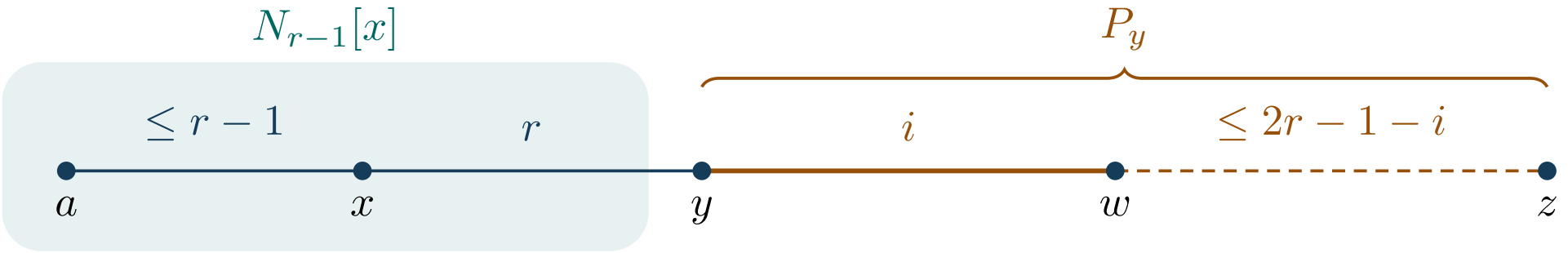
\begin{figure}[H]
\centering
\begin{tikzpicture}[x=1cm,y=1cm,font=\small,line width=.7pt]
  \fill[sea!9,rounded corners=9pt] (-.52,-.65) rectangle (4.72,.88);
  \node[sea] at (2.1,1.15) {$N_{r-1}[x]$};
  \draw[ink] (0,0) -- (5.15,0);
  \draw[ochre,line width=1.1pt] (5.15,0) -- (8.5,0);
  \draw[ochre,densely dashed] (8.5,0) -- (12,0);
  \foreach \p/\v in {0/a,2.4/x,5.15/y,8.5/w,12/z}{
      \fill[ink] (\p,0) circle (.075);
      \node[below=2pt] at (\p,0) {$\v$};
  }
  \node[above=3pt,ink] at (1.2,0) {$\le r-1$};
  \node[above=3pt,ink] at (3.77,0) {$r$};
  \node[above=3pt,ochre] at (6.825,0) {$i$};
  \node[above=3pt,ochre] at (10.25,0) {$\le 2r-1-i$};
  \draw[ochre,decorate,decoration={brace,amplitude=4pt}] (5.15,.68) -- (12,.68);
  \node[ochre] at (8.575,1.15) {$P_y$};
\end{tikzpicture}
\caption{Counting clusters through~$x$ when~$\operatorname{dist}_G(x,y)=r$.
The walk from~$a$ first reaches a vertex earlier than~$a$ at~$w$.
Once we know~$w$ and the number~$i$ of steps from~$y$ to~$w$, the center~$z$ is the smallest vertex of~$N_{2r-1-i}[w]$.}
\label{fig:cover-path}
\end{figure}

For each such~$w$ we have at most~$2r$ choices for~$i$, as~$w$ may occur after~$0,\ldots,2r-1$ steps on~$P_y$.
By~\eqref{eq:recover-center} we have only one choice for~$z$ once~$w$ and~$i$ are fixed.
Including also the possibility that~$z=a$, we have so far counted at most
\[
  1+2r\bigl(|\SReach_{4r-2}[G,L,a]|-1\bigr)
\]
different centers.

It remains to consider the case that~$x$ belongs to a cluster because it lies on a path~$P_y$ for some~$y\notin N_r[x]$.
In this case we reach~$x$ after at least~$r+1$ steps on~$P_y$, and hence by~\eqref{eq:recover-center} with~$w=x$ we have at most~$r-1$ further choices for~$z$.
Adding the two bounds gives the desired bound on the multiplicity.
Clearly, the clusters can be computed in polynomial time by breadth-first search.
\end{proof}

Choosing an order of minimum width at radius~$4r-2$ in \cref{thm:order-cover} proves \cref{cor:cover-intro}.
For a class of polynomial expansion we need not find an order of minimum width if we only want a polynomial bound on the multiplicity.
We can compute the order of \cref{thm:main} once in polynomial time and use it for every~$r\ge1$ to construct an $r$-neighborhood cover of radius at most~$3r-1$ and multiplicity polynomial in~$r$.

\subsection{At which radius do we need the coloring number?}

In the above proof we chose the center of~$y$ at distance at most~$2r-1$ from~$y$ in order to make sure that on the way from~$x$ to~$y$ we could not encounter a vertex smaller than~$a$ before reaching~$y$ itself.
What happens if we choose the center a little closer to~$y$?
We may then encounter such a vertex~$w$ already on the way to~$y$, but we will still have a bound on the distance from~$w$ to~$y$ which is strictly smaller than~$r$.
This will allow us to repeat the argument with~$w$ in the role of~$x$.

\begin{theorem}\label{thm:cover-scale}
Let~$r\le s\le 2r-1$ be positive integers and let~$q$ be the least integer with~$2^q(s+1-r)\ge s+1$.
Every graph~$G$ has an $r$-neighborhood cover of radius at most~$r+s$ and multiplicity at most
\[
  (s+1)\scol_{2s}(G)^q+s-r .
\]
\end{theorem}
\begin{proof}
Fix an order~$L$ of width~$k=\scol_{2s}(G)$ at radius~$2s$ and construct the clusters as in the proof of \cref{thm:order-cover}, where now every vertex~$y$ chooses~$f_s(y)$ as its center.
Clearly, the radius of each cluster is at most~$r+s$.
For~$0\le t\le r$ let~$F(t)$ be the maximum, over all vertices~$x$, of the number of different centers chosen by the vertices of~$N_t[x]$.
Note that we keep~$s$ fixed, that is, we always choose the center of~$y$ in~$N_s[y]$.
For convenience we put~$F(t)=0$ for~$t<0$.
We claim that for~$1\le t\le r$ we have
\[
 F(t)\le 1+(k-1)\bigl(s+F(2t-s-1)\bigr).
\]

Fix a vertex~$x$ and let~$a=f_{s-t}(x)$.
As~$a\in N_s[y]$ for every~$y\in N_t[x]$, the center chosen by~$y$ is again either~$a$ or a vertex smaller than~$a$.
In the latter case let~$w$ be the first vertex smaller than~$a$ on the walk from~$a$ via~$x$ and~$y$ to this center, where we choose the walk as in the proof of \cref{thm:order-cover}.
If we stop at~$w$ and delete repetitions, we obtain a path witnessing that~$w$ is strongly~$2s$-reachable from~$a$, as the whole walk has length at most~$(s-t)+t+s=2s$.
Hence there are at most~$k-1$ choices for~$w$.

If we encounter~$w$ for the first time after taking at least one step from~$y$ along~$P_y$, we have at most~$s$ choices for the center by the same argument as in~\eqref{eq:recover-center}.
Otherwise~$w$ lies on the shortest path from~$x$ to~$y$, possibly~$w=y$.
As~$w$ is smaller than~$a$, we have~$w\notin N_{s-t}[x]$, and hence from~$w$ it takes at most~$t-(s-t+1)=2t-s-1$ more steps to reach~$y$.
For a fixed~$w$ we therefore have at most~$F(2t-s-1)$ choices for the center in this case, which proves the claim.

Observe now that when replacing~$t$ by~$2t-s-1$ we double the difference~$s+1-t$.
Hence, starting with~$t=r$, after~$q$ steps we arrive at an argument which is at most zero, where~$F$ is at most one.
Applying the recurrence in reverse order, we first obtain the bound~$B=1+(k-1)(s+1)$, and each further application increases the bound by a factor of at most~$k$, as~$1+(k-1)s\le B$.
We conclude that~$F(r)\le Bk^{q-1}\le(s+1)k^q$.
As before, we have at most~$s-r$ additional centers for which~$x$ lies on a path~$P_y$ with~$y\notin N_r[x]$.
\end{proof}

In particular, for~$s=r$ we have~$q=\lceil\log_2(r+1)\rceil$ and obtain radius at most~$2r$ and multiplicity at most~$(r+1)\scol_{2r}(G)^{\lceil\log_2(r+1)\rceil}$.
If we fix~$0<\delta<1$ and choose~$s=r+\lfloor\delta r\rfloor$, then~$s+1-r>\delta r$ and~$s+1\le2r$, so that~$q$ is bounded by a constant depending only on~$\delta$.
Hence on classes of polynomial expansion we obtain radius at most~$(2+\delta)r$ and polynomial multiplicity.

\section{Concluding remarks}

To answer the question of Joret and Wood it would have sufficed to find, for every radius~$r$, an order in which the number of vertices strongly~$r$-reachable from any vertex is bounded by a polynomial in~$r$ depending only on the class.
As we have seen, on every class of polynomial expansion we can in fact compute a single such order for all radii in polynomial time.
It would be interesting to see how far we can improve the bound of \cref{thm:main}.
In particular, how much do we lose, if anything, by asking for the same order for all radii?

In our earlier paper~\cite{SiebertzProbabilistic} we used neighborhood covers to construct a vertex order in the case of bounded degree.
Here we went in the other direction and showed that, given a vertex order, we can construct neighborhood covers whose multiplicity we can bound in terms of the strong coloring numbers of this order.
For fixed maximum degree the bound on the multiplicity in our earlier paper is still considerably better.
There we obtained multiplicity~$\oo(r)$ and radius~$\oo(r^2)$, whereas here we obtain linear radius and polynomial multiplicity without any assumption on the maximum degree.

It is now natural to ask how we can use these orders and neighborhood covers in algorithms.
In Appendix~\ref{app:applications} we give a glimpse of what is possible by showing how to use a single vertex order to find both a large packing and a small hitting set for a family of connected subgraphs of bounded radius.

We would like to conclude with the following question about neighborhood covers.
Does every class~$\Cc$ of polynomial expansion admit a polynomial~$p$ such that for every~$G\in\Cc$ and every integer~$r\ge1$ there is an $r$-neighborhood cover of~$G$ of radius at most~$2r$ and multiplicity at most~$p(r)$?

\clearpage
\newcommand{\bibformat}{\small\raggedright
  \setlength{\itemsep}{2.5pt}\setlength{\parsep}{0pt}\setlength{\parskip}{0pt}}
\bibliographystyle{manuscript}
\bibliography{references}

@inproceedings{AwerbuchPelegPartitions,
  author = {Awerbuch, B. and Peleg, D.},
  title = {Sparse partitions},
  booktitle = {Proceedings of FOCS 1990},
  year = {1990},
  pages = {503--513},
  doi = {10.1109/FSCS.1990.89571}
}

@article{ShallowBrambles,
  author = {Bousquet, N. and {Cames van Batenburg}, W. and Esperet, L. and Joret, G. and Micek, P.},
  title = {Shallow brambles},
  journal = {Discrete Mathematics \& Theoretical Computer Science},
  volume = {27},
  number = {3},
  year = {2025},
  articleno = {12},
  doi = {10.46298/dmtcs.15257}
}

@misc{SeparationWidth,
  author = {Drabik, K. and Dumas, M. and M\"ahlmann, N. and Przybyszewski, W. and Toru\'nczyk, S.},
  title = {Flips and merge-width in sparse graphs},
  howpublished = {Preprint},
  year = {2026},
  url = {https://arxiv.org/abs/2602.12926v2}
}

@inproceedings{DrangeEtAl2016,
  author = {Drange, P. G. and Dregi, M. S. and Fomin, F. V. and Kreutzer, S. and Lokshtanov, D. and Pilipczuk, Marcin and Pilipczuk, Micha\l{} and Reidl, F. and {S\'anchez Villaamil}, F. and Saurabh, S. and Siebertz, S. and Sikdar, S.},
  title = {Kernelization and Sparseness: the Case of Dominating Set},
  booktitle = {Proceedings of STACS 2016},
  series = {LIPIcs},
  volume = {47},
  year = {2016},
  pages = {31:1--31:14},
  doi = {10.4230/LIPIcs.STACS.2016.31}
}

@article{DvorakDomination2013,
  author = {Dvo\v{r}\'ak, Z.},
  title = {Constant-factor approximation of the domination number in sparse graphs},
  journal = {European Journal of Combinatorics},
  volume = {34},
  year = {2013},
  pages = {833--840},
  doi = {10.1016/j.ejc.2012.12.004}
}

@article{DvorakOssonaWu,
  author = {Dvo\v{r}\'ak, Z. and {Ossona de Mendez}, P. and Wu, H.},
  title = {1-Subdivisions, the Fractional Chromatic Number and the Hall Ratio},
  journal = {Combinatorica},
  volume = {40},
  year = {2020},
  pages = {759--774},
  doi = {10.1007/s00493-020-4223-9},
  urlprefix = {Preprint at},
  url = {https://arxiv.org/abs/1812.07327v2}
}

@inproceedings{DvorakEtAlIntersection,
  author = {Dvo\v{r}\'ak, Z. and Pek\'arek, J. and Ueckerdt, T. and Yuditsky, Y.},
  title = {Weak coloring numbers of intersection graphs},
  booktitle = {Proceedings of SoCG 2022},
  series = {LIPIcs},
  volume = {224},
  year = {2022},
  pages = {39:1--39:15},
  doi = {10.4230/LIPIcs.SoCG.2022.39}
}

@article{EsperetRaymond2018,
  author = {Esperet, L. and Raymond, J.-F.},
  title = {Polynomial expansion and sublinear separators},
  journal = {European Journal of Combinatorics},
  volume = {69},
  year = {2018},
  pages = {49--53},
  doi = {10.1016/j.ejc.2017.09.003},
  urlprefix = {Preprint at},
  url = {https://arxiv.org/abs/1705.01438}
}

@article{GroheEtAlColoringCovering,
  author = {Grohe, M. and Kreutzer, S. and Rabinovich, R. and Siebertz, S. and Stavropoulos, K.},
  title = {Coloring and covering nowhere dense graphs},
  journal = {SIAM Journal on Discrete Mathematics},
  volume = {32},
  number = {4},
  year = {2018},
  pages = {2467--2481},
  doi = {10.1137/18M1168753}
}

@article{GroheKreutzerSiebertz2017,
  author = {Grohe, M. and Kreutzer, S. and Siebertz, S.},
  title = {Deciding first-order properties of nowhere dense graphs},
  journal = {Journal of the ACM},
  volume = {64},
  number = {3},
  year = {2017},
  articleno = {17},
  pages = {1--32},
  doi = {10.1145/3051095}
}

@article{UniformOrderings,
  author = {van den Heuvel, J. and Kierstead, H. A.},
  title = {Uniform orderings for generalized coloring numbers},
  journal = {European Journal of Combinatorics},
  volume = {91},
  year = {2021},
  eid = {103214},
  doi = {10.1016/j.ejc.2020.103214}
}

@article{VanDenHeuvelEtAl2017,
  author = {van den Heuvel, J. and {Ossona de Mendez}, P. and Quiroz, D. and Rabinovich, R. and Siebertz, S.},
  title = {On the generalised colouring numbers of graphs that exclude a fixed minor},
  journal = {European Journal of Combinatorics},
  volume = {66},
  year = {2017},
  pages = {129--144},
  url = {https://arxiv.org/abs/1602.09052}
}

@article{KiersteadYang,
  author = {Kierstead, H. A. and Yang, D.},
  title = {Orderings on graphs and game coloring number},
  journal = {Order},
  volume = {20},
  year = {2003},
  pages = {255--264},
  doi = {10.1023/B:ORDE.0000026489.93166.cb}
}

@inproceedings{KreutzerEtAl2016,
  author = {Kreutzer, S. and Pilipczuk, M. and Rabinovich, R. and Siebertz, S.},
  title = {The generalised colouring numbers on classes of bounded expansion},
  booktitle = {Proceedings of MFCS 2016},
  series = {LIPIcs},
  volume = {58},
  year = {2016},
  pages = {85:1--85:13},
  doi = {10.4230/LIPIcs.MFCS.2016.85}
}

@article{LickWhite1970,
  author = {Lick, D. R. and White, A. T.},
  title = {$k$-degenerate graphs},
  journal = {Canadian Journal of Mathematics},
  volume = {22},
  year = {1970},
  pages = {1082--1096}
}

@misc{McCarty,
  author = {McCarty, R.},
  title = {Representing graphs with sublinear separators},
  howpublished = {Banff},
  month = {24 November},
  year = {2021},
  url = {https://web.math.princeton.edu/~rm1850/McCarty-Banff-Nov-24.pdf}
}

@misc{MicekUeckerdtGrids,
  author = {Micek, P. and Ueckerdt, T.},
  title = {Strong coloring numbers of grids},
  howpublished = {Preprint},
  year = {2026},
  url = {https://arxiv.org/abs/2610.21506}
}

@inproceedings{NadaraEtAlUQW,
  author = {Nadara, W. and Pilipczuk, M. and Rabinovich, R. and Reidl, F. and Siebertz, S.},
  title = {Empirical Evaluation of Approximation Algorithms for Generalized Graph Coloring and Uniform Quasi-Wideness},
  booktitle = {Proceedings of SEA 2018},
  series = {LIPIcs},
  volume = {103},
  year = {2018},
  pages = {14:1--14:16},
  note = {Journal version in ACM Journal of Experimental Algorithmics \textbf{24} (2019), article~2.6},
  doi = {10.4230/LIPIcs.SEA.2018.14},
  urlprefix = {Full version at},
  url = {https://arxiv.org/abs/1802.09801}
}

@article{GradI,
  author = {Ne{\v s}et{\v r}il, J. and {Ossona de Mendez}, P.},
  title = {Grad and classes with bounded expansion I. Decompositions},
  journal = {European Journal of Combinatorics},
  volume = {29},
  year = {2008},
  pages = {760--776}
}

@article{StructuralSparsity,
  author = {Ne{\v s}et{\v r}il, J. and {Ossona de Mendez}, P.},
  title = {Structural sparsity},
  journal = {Russian Mathematical Surveys},
  volume = {71},
  year = {2016},
  pages = {79--107},
  doi = {10.1070/RM9688}
}

@article{PyberRodlSzemeredi,
  author = {Pyber, L. and R\"odl, V. and Szemer\'edi, E.},
  title = {Dense graphs without 3-regular subgraphs},
  journal = {Journal of Combinatorial Theory, Series B},
  volume = {63},
  year = {1995},
  pages = {41--54},
  doi = {10.1006/jctb.1995.1004}
}

@phdthesis{SiebertzThesis2016,
  author = {Siebertz, S.},
  title = {Nowhere Dense Classes of Graphs: Characterisations and Algorithmic Meta-Theorems},
  school = {Technische Universit\"at Berlin},
  series = {Foundations of Computing},
  volume = {5},
  publisher = {Universit\"atsverlag der TU Berlin},
  year = {2016},
  note = {Doctoral dissertation, Technische Universit\"at Berlin, defended 2015}
}

@article{SiebertzSurvey,
  author = {Siebertz, S.},
  title = {On the generalized coloring numbers},
  journal = {Computer Science Review},
  volume = {59},
  year = {2026},
  eid = {100855},
  doi = {10.1016/j.cosrev.2025.100855},
  urlprefix = {Full version at},
  url = {https://arxiv.org/abs/2501.08698v3}
}

@misc{SiebertzProbabilistic,
  author = {Siebertz, S.},
  title = {Two probabilistic characterizations of polynomial expansion and strong coloring numbers in classes excluding a topological minor},
  howpublished = {Preprint},
  year = {2026}
}

@article{Zhu2009,
  author = {Zhu, X.},
  title = {Colouring graphs with bounded generalized colouring number},
  journal = {Discrete Mathematics},
  volume = {309},
  number = {18},
  year = {2009},
  pages = {5562--5568},
  doi = {10.1016/j.disc.2008.03.024}
}
\clearpage
\appendix
\section{Balanced neighborhood separators and bounded expansion}\label{app:separators}

We come back to \cref{lem:thin}, stating that for every set~$T$ of terminals and every~$0<\varepsilon<1$ we can delete at most~$\varepsilon|T|$ vertices so that the number of terminals in each remaining $r$-neighborhood is bounded by a polynomial in~$r$, $\nabla_{r-1}(G)$ and~$1/\varepsilon$.
For which classes of graphs can we bound this number in terms of~$r$ and~$\varepsilon$ alone?
Recall that a class of graphs is nowhere dense if for every integer~$s\ge0$ there is a bound on the order of a clique which occurs as a depth-$s$ minor of a graph in the class.

Ne\v set\v ril and Ossona de Mendez~\cite[Theorem~42]{StructuralSparsity} used uniform quasi-wideness to obtain small neighborhood separators in nowhere dense classes, measuring distances in the subgraph induced by the given set of vertices.
We use the formulation from our survey \mbox{\cite[Definition~7.14 and Theorem~7.15 in the full version]{SiebertzSurvey}}, where we only count terminals but allow paths to go through vertices outside the terminal set.
For every nowhere dense class~$\Cc$, every integer~$r\ge1$ and every~$\eta>0$ there is a number~$s=s(r,\eta)$ such that for every~$G\in\Cc$ and every~$T\subseteq V(G)$ we can delete at most~$s$ vertices so that each remaining $r$-neighborhood contains at most~$\eta|T|$ terminals.
We call such a set of deleted vertices a \emph{balanced neighborhood separator}.

In \cref{lem:thin} the roles of the two bounds are interchanged.
We allow ourselves to delete a small fraction of~$|T|$ vertices and ask for an absolute bound on the number of terminals in each remaining $r$-neighborhood.
Let us first see how easily we can do this if we have a bound on the weak coloring numbers.

\subsection{A bound in terms of the weak coloring numbers}

\begin{lemma}\label{lem:weak-separator}
Let~$G$ be a graph, let~$T\subseteq V(G)$, let~$r\ge1$ be an integer and let~$0<\varepsilon<1$.
There exists a set~$U\subseteq V(G)$ such that
\[
  |U|\le\varepsilon|T|
  \qquad\text{and}\qquad
  |N_r^{G-U}[v]\cap T|\le\frac{\wcol_r(G)^2}{\varepsilon}
  \quad\text{for every }v\notin U.
\]
\end{lemma}

\begin{proof}
We use the same observation as in our proof of uniform quasi-wideness with Nadara, Pilipczuk, Rabinovich and Reidl~\cite[Claim~4.6 in the full version]{NadaraEtAlUQW}.
Fix an order~$L$ witnessing~$k=\wcol_r(G)$ and for every vertex~$x$ let~$T_x$ be the set of terminals from which~$x$ is weakly~$r$-reachable in~$L$.
As each terminal belongs to at most~$k$ of these sets, we have
\[
  \sum_{x\in V(G)}|T_x|\le k|T|.
\]
Hence there are at most~$\varepsilon|T|$ vertices~$x$ with~$|T_x|>k/\varepsilon$, and we take these vertices as our set~$U$.

Consider a vertex~$v\notin U$ and a path of length at most~$r$ in~$G-U$ from~$v$ to a terminal~$u$.
The smallest vertex~$x$ of this path in~$L$ is weakly~$r$-reachable both from~$v$ and from~$u$.
Hence there are at most~$k$ choices for~$x$, and as~$x\notin U$, for each such choice there are at most~$k/\varepsilon$ choices for~$u\in T_x$.
\end{proof}

By the result of Zhu~\cite{Zhu2009}, on classes of bounded expansion this gives a bound depending only on the class, $r$ and~$\varepsilon$.
However, even on classes of linear expansion the weak coloring numbers can grow superpolynomially in~$r$~\cite{GroheEtAlColoringCovering}.
To count the vertices strongly~$r$-reachable from~$v$ in its own layer and the few layers immediately below it, we need the polynomial bound of \cref{lem:thin}.

\subsection{A characterization of bounded expansion}

As in \cref{lem:thin,lem:weak-separator}, we want to delete a set~$U$ of at most~$\varepsilon|T|$ vertices so that each remaining $r$-neighborhood contains only a few terminals.
We now ask in addition that every vertex outside~$U$ have a small $r$-projection onto~$U$.
As we already observed before the proof of \cref{lem:thin}, we can ensure this on classes of bounded expansion by taking one more $r$-closure.
With this additional requirement we obtain the following new characterization of classes with bounded (polynomial) expansion.

\begin{theorem}\label{thm:projection-separator}
A class~$\Cc$ of graphs has bounded expansion if and only if there is a function~$b$ with the following property.
For every~$G\in\Cc$, every~$T\subseteq V(G)$, every integer~$r\ge1$ and every~$0<\varepsilon<1$ there is a set~$U\subseteq V(G)$ of size at most~$\varepsilon|T|$ such that
\[
   |N_r^{G-U}[v]\cap T|+|\Proj_r(v,U)|\le b(r,1/\varepsilon)
   \qquad\text{for every }v\notin U.
\]
Furthermore, $\Cc$ has polynomial expansion if and only if we can choose~$b$ to be a polynomial.
\end{theorem}

\begin{proof}
Assume first that~$\Cc$ has bounded expansion and let~$g_r$ be a common integer upper bound on~$\nabla_{r-1}(G)$ for~$G\in\Cc$.
With~$D_r$ and~$\beta_r$ as in \cref{lem:closure}, apply \cref{lem:thin} with~$\varepsilon/D_r$ in place of~$\varepsilon$ and let~$U_0$ be the resulting deletion set.
We take as~$U$ an $r$-closure of~$U_0$ in~$G$.
Then~$|U|\le D_r|U_0|\le\varepsilon|T|$ and~$|\Proj_r(v,U)|\le\beta_r$ for every~$v\notin U$.
As~$U_0\subseteq U$, every path in~$G-U$ is also a path in~$G-U_0$, so the bound on the number of terminals still holds.
All these bounds are polynomial in~$r$, $g_r$ and~$1/\varepsilon$, which also proves the forward implication for polynomial expansion.

For the converse it suffices to consider~$\varepsilon=1/2$.
Fix a depth-$s$ minor model of a graph~$H$ in~$G\in\Cc$ and choose as terminals one center of each branch set.
Let~$r=2s+1$ and choose~$U$ as in the statement.
As the branch sets are pairwise disjoint and~$|U|\le |T|/2$, there is a vertex~$x$ of~$H$ whose entire branch set is disjoint from~$U$.
Let~$v$ be its center.

For each neighbor~$y$ of~$x$ in~$H$ we can go from~$v$ to the center of the branch set of~$y$ in at most~$2s+1$ steps, using only the two branch sets.
If this path avoids~$U$, we count the center of the branch set of~$y$ in~$N_r^{G-U}[v]\cap T$.
Otherwise we count the first vertex of~$U$ on the path in~$\Proj_r(v,U)$.
In either case the vertex we count belongs to the branch set of~$y$, and hence we count distinct vertices for distinct neighbors of~$x$.
Thus~$x$ has degree at most~$b(2s+1,2)$ in~$H$.
As every subgraph of~$H$ is again a depth-$s$ minor of~$G$, this bounds the degeneracy of~$H$ and consequently
\[
   \nabla_s(G)\le b(2s+1,2).\qedhere
\]
\end{proof}

\subsection{What if we only count the terminals?}\label{app:only-terminals}

In the preceding proof we needed the projection bound only for paths which meet~$U$.
Without this bound we can still count all neighbors of~$x$ whose branch sets are disjoint from~$U$.
This leads to a question of Dvo\v r\'ak, Ossona de Mendez and Wu~\cite[Problem~8 in the arXiv version]{DvorakOssonaWu}.
Recall that the \emph{Hall ratio} of a graph~$H$ is
\[
   \rho(H)=\max_{J\subseteq H}\frac{|V(J)|}{\alpha(J)},
\]
where~$\alpha(J)$ denotes the maximum size of an independent set in~$J$.
Dvo\v r\'ak, Ossona de Mendez and Wu asked whether a class has bounded expansion if for every~$s$ the Hall ratios of the depth-$s$ minors of graphs in the class are bounded by a function of~$s$.

\begin{lemma}\label{lem:terminal-hall}
Suppose that for every set~$T$ of terminals in~$G$ we can delete at most~$|T|/2$ vertices so that each remaining $(2s+1)$-neighborhood contains at most~$b$ terminals.
Then every depth-$s$ minor of~$G$ has Hall ratio at most~$2b$.
\end{lemma}

\begin{proof}
Let~$J$ be any subgraph of a depth-$s$ minor of~$G$ and take as terminals the centers of the branch sets of a model of~$J$.
At least half of the branch sets are disjoint from the deletion set.
The corresponding vertices induce a subgraph of~$J$ of maximum degree at most~$b-1$.
Indeed, the $(2s+1)$-neighborhood of each of their centers still contains the center itself and the centers of all neighboring branch sets in this subgraph.
By greedily coloring this subgraph with at most~$b$ colors we find an independent set of size at least~$|V(J)|/(2b)$.
\end{proof}

In particular the conclusion of \cref{lem:thin}, even with an arbitrary bound depending only on the class, $r$ and~$\varepsilon$, implies nowhere denseness, as the Hall ratio of a clique is its order.
It does not hold for all nowhere dense classes, as Dvo\v r\'ak, Ossona de Mendez and Wu~\cite[Proposition~1 in the arXiv version]{DvorakOssonaWu} gave an example of a nowhere dense class of unbounded Hall ratio.

We now show that we cannot omit the projection bound in the characterization of bounded expansion, even if we insist on the dependence on~$\varepsilon$ given by \cref{lem:weak-separator}.

\begin{theorem}\label{thm:terminal-example}
There is a subgraph-closed class~$\Cc$ of graphs of unbounded average degree and a function~$f$ such that for every~$G\in\Cc$, every~$T\subseteq V(G)$, every integer~$r\ge1$ and every~$0<\varepsilon<1$ there exists a set~$U\subseteq V(G)$ with
\[
  |U|\le\varepsilon|T|
  \qquad\text{and}\qquad
  |N_r^{G-U}[v]\cap T|\le f(r)/\varepsilon
  \quad\text{for every }v\notin U.
\]
\end{theorem}

Taking~$\varepsilon=1/2$ and~$r=2s+1$ in \cref{thm:terminal-example}, we obtain from \cref{lem:terminal-hall} the following negative answer to the question of Dvo\v r\'ak, Ossona de Mendez and Wu.
More precisely, we get the bound~$4f(2s+1)$.

\begin{corollary}\label{cor:hall}
There is a subgraph-closed class of graphs of unbounded average degree such that for every~$s\ge0$ the Hall ratios of all depth-$s$ minors of graphs in the class are bounded by a function of~$s$.
\end{corollary}

\subsection{The construction}\label{app:construction}

For each integer~$d\ge1$ we construct a bipartite graph~$G_d$ of average degree at least~$d$.
We use an idea of Pyber, R\"odl and Szemer\'edi~\cite{PyberRodlSzemeredi}, also used by Dvo\v r\'ak, Ossona de Mendez and Wu~\cite[Theorem~2 in the arXiv version]{DvorakOssonaWu}.
We divide one side of the bipartition into sets~$Y_1,\ldots,Y_m$ of rapidly decreasing sizes.
Given a set of terminals, we will be able to delete all the sets~$Y_i$ from some point on.
Of the sets that remain, we will treat the last one separately.
We arrange that its vertices are far apart once we have deleted the later sets, and that in the graph preceding this last set all small subgraphs have very sparse shallow minors.

\begin{lemma}\label{lem:separated-parts}
For every integer~$d\ge1$ there is a bipartite graph~$G_d$ with sides~$A$ and~$Y_1\mathbin{\dot\cup}\cdots\mathbin{\dot\cup}Y_m$ such that each vertex of~$A$ has degree~$d$, $|Y_1|=|A|/2$ and~$|Y_{i+1}|\le |Y_i|/2$ for~$1\le i<m$.
Write~$F_i=G_d[A\cup Y_1\cup\cdots\cup Y_i]$ for~$0\le i\le m$, so that~$F_0=G_d[A]$.
We can choose the graph so that the following holds for every~$1\le i\le m$.
\begin{enumerate}[label=\textup{(\roman*)},itemsep=2pt]
\item Distinct vertices of~$Y_i$ have distance greater than~$2d$ in~$F_i$.
\item If~$B$ is the maximum size of a $d$-neighborhood in~$F_{i-1}$, then every subgraph~$H$ of~$F_{i-1}$ on at most~$4B^2|Y_i|$ vertices satisfies~$\nabla_{d-1}(H)\le2$.
\end{enumerate}
\end{lemma}

Let us first see how to use the two properties of the lemma.

\begin{proof}[Proof of \cref{thm:terminal-example}]
Take as~$\Cc$ the class of all subgraphs of the graphs~$G_d$ of \cref{lem:separated-parts}.
As~$\sum_i|Y_i|\le |A|$ and~$G_d$ has~$d|A|$ edges, its average degree is at least~$d$.
It suffices to prove the assertion about terminals for the graphs~$G_d$ themselves, as for a subgraph we can use the same terminals and simply intersect the deletion set with the vertex set of the subgraph.

Fix~$r\ge1$ and consider first~$d\ge r$.
Let~$T$ be a nonempty set of~$t$ terminals in~$G_d$ and fix~$0<\varepsilon<1$.
Choose~$j$ to be the largest index for which
\[
   |Y_j|\ge\varepsilon t/4.
\]
Such an index exists since~$t\le 2|A|=4|Y_1|$.
We delete all vertices of~$Y_{j+1},\ldots,Y_m$, which costs us fewer than~$\varepsilon t/2$ vertices as the sizes decrease by a factor of at least two.

We are left with~$F_j$.
By~\textup{(i)} the $r$-neighborhoods of the vertices of~$Y_j$ in~$F_j$ are pairwise disjoint.
Hence we can delete all vertices of~$Y_j$ whose $r$-neighborhood contains more than~$4/\varepsilon$ terminals at a cost of at most~$\varepsilon t/4$ vertices.
From any remaining vertex~$v$ we can reach at most one vertex of~$Y_j$ in at most~$r$ steps.
Consequently all paths of length at most~$r$ from~$v$ to terminals which pass through~$Y_j$, including at either endpoint, lead to at most~$4/\varepsilon$ distinct terminals.

It remains to consider the paths which lie entirely in~$F_{j-1}$.
Write~$B$ for the maximum size of a $d$-neighborhood in~$F_{j-1}$.
If~$B\le 1/\varepsilon$, these paths lead to at most~$1/\varepsilon$ terminals from any one vertex and we are done.
Otherwise let~$T'=T\cap V(F_{j-1})$ and assume that~$T'$ is nonempty, as otherwise there are no such paths.
Let~$H$ be the subgraph of~$F_{j-1}$ induced by the union of the $r$-neighborhoods of the terminals in~$T'$.
Note that every path under consideration lies entirely in~$H$, as we can follow it backwards from its terminal.
By the choice of~$j$ and as~$1/\varepsilon<B$, we have
\[
  |V(H)|\le tB\le 4B|Y_j|/\varepsilon\le 4B^2|Y_j|.
\]

It follows from~\textup{(ii)} that~$\nabla_{r-1}(H)\le2$.
Here we only need a bound on~$\wcol_r(H)$ which is independent of~$d$.
The earlier bound on the strong coloring numbers recalled in the introduction already gives~$\wcol_r(H)\le\scol_r(H)^r\le(8Cr)^{r^2}=:k(r)$.
By \cref{lem:weak-separator} applied to~$H$ and~$T'$ with~$\varepsilon/4$ in place of~$\varepsilon$, we can delete at most~$\varepsilon t/4$ further vertices so that these paths lead to at most~$4k(r)^2/\varepsilon$ terminals from any one remaining vertex.

Altogether we have deleted at most~$\varepsilon t$ vertices and we may take~$f(r)=4+4k(r)^2$ for all~$d\ge r$, where we take~$k(r)\ge1$.
For the finitely many graphs~$G_d$ with~$d<r$ we simply increase~$f(r)$ to be at least their number of vertices.
\end{proof}

\begin{proof}[Proof of \cref{lem:separated-parts}]
Fix~$d$ and consider a sequence of positive integers~$a_1,a_2,\ldots$, starting with~$a_1=2$, where each~$a_{i+1}$ is a multiple of~$a_i$ and at least twice as large.
We will specify below how fast this sequence has to grow.
For a suitable~$m$ and a sufficiently large multiple~$n$ of~$a_m$ we take
\[
  |A|=n,\qquad |Y_i|=n/a_i\quad (1\le i\le m).
\]
For each~$i$ we first prescribe a possible neighbor~$\pi_i(x)\in Y_i$ for every~$x\in A$, in such a way that each vertex of~$Y_i$ is prescribed exactly~$a_i$ times.
We will choose these maps at random to get~\textup{(ii)}.
To get~\textup{(i)} we will use only some of the prescribed edges, and this part of the argument works for every choice of the maps.

\paragraph{Keeping the vertices of each set far apart.}
We start with the independent set~$A$ and add the sets~$Y_i$ one at a time, in order of increasing index.
When adding~$Y_i$ we choose a set~$S\subseteq A$ whose vertices have pairwise distance greater than~$2d$ in the graph constructed so far and add just the edges~$x\pi_i(x)$ for~$x\in S$.
This guarantees~\textup{(i)}.
Indeed, between two consecutive vertices of~$Y_i$ on a path in~$F_i$ we have to go in~$F_{i-1}$ from one vertex of~$S$ to a different vertex of~$S$, as each of them has only one neighbor in~$Y_i$.

We would like to give each vertex of~$A$ one new neighbor in each of~$d$ rounds.
The difficulty is that when we add the edges for some vertices of~$A$, we may decrease the distances between the vertices for which we still have to add an edge in this round.
We therefore proceed as follows.

Suppose that we want to give each vertex of a set~$S\subseteq A$ one new neighbor and that the vertices of~$S$ are at pairwise distance at least~$p$ in the current graph~$F_i$.
We start each round with~$S=A$ and~$p=1$.
If~$p>2d$, we can use the next set~$Y_{i+1}$ for all of~$S$ as described above.
Otherwise we partition~$S$ into sets whose vertices have pairwise distance at least~$2p$ in~$F_i$ and apply the procedure recursively to these sets one after the other, with~$2p$ in place of~$p$.
In each call we work in the graph constructed by the time we come to this set.

Why are the distances still at least~$2p$ when we come to one of these sets?
Consider a path between two distinct vertices of this set which uses a vertex added since we made the partition.
The neighbor just before the first new vertex and the neighbor just after the last new vertex on the path both belong to parts of~$S$ already processed.
The initial and final segments of the path up to these two neighbors lie in~$F_i$ and each has length at least~$p$, as its endpoints are distinct vertices of~$S$.
Hence the path has length at least~$2p+2$.

It is important that we can bound the number~$m$ of sets needed for the~$d$ rounds independently of~$n$ and of the maps~$\pi_i$.
Put~$a_0=0$.
As the maximum degree of~$F_i$ is at most~$i+a_i$, we can form the partition greedily with at most~$(1+i+a_i)^{2p}$ parts, by giving different colors to vertices at distance less than~$2p$.
The number of parts is thus bounded in terms of the index at the start of the call, before we process any of its parts.
Now the depth of the recursion is bounded as we double~$p$ in each call.
By induction on the remaining depth, an upper bound on the index at the start of a call gives an upper bound on the index at its end.
Indeed, in the last call we only increase the index by one, and otherwise we apply the bound for the smaller depth successively as many times as we have parts.
Starting at index zero and repeating this argument for~$d$ rounds gives the desired bound~$m$.
If we need fewer sets, we add the remaining sets as isolated vertices.

\paragraph{Keeping small subgraphs sparse.}
Let~$H_i$ be the graph on~$A\cup Y_1\cup\cdots\cup Y_i$ with \emph{all} prescribed edges up to index~$i$.
As~$F_i$ is a subgraph of~$H_i$, it suffices to prove a suitable bound for~$H_i$.
Write
\[
  B_i=(1+i+a_i)^d,\qquad
  \gamma_i=\frac{4B_i^2}{a_{i+1}},\qquad
  \delta=\frac{1}{4d+2}.
\]
Every $d$-neighborhood in~$H_i$ has size at most~$B_i$, since the maximum degree is at most~$i+a_i$.
We claim that we can choose the maps so that for every~$1\le i<m$ every subgraph of~$H_i$ on at most~$\gamma_i n$ vertices has density less than~$1+\delta$.

To see why this suffices, suppose that such a subgraph has a depth-$(d-1)$ minor on~$h$ vertices with at least~$2h$ edges.
Choose exactly~$2h$ of these edges and a corresponding edge between branch sets for each of them.
In each branch set take a tree of shortest paths from the center and keep only the paths to the endpoints of the chosen edges, always keeping the center.
As the~$4h$ endpoints each require at most~$d-1$ steps from their center, the resulting trees have altogether~$q\le h+4h(d-1)$ vertices.
Together with the chosen edges they give a subgraph with~$q-h+2h=q+h$ edges and hence of density greater than~$1+\delta$, a contradiction.
As~$\gamma_i n=4B_i^2|Y_{i+1}|$, this gives~\textup{(ii)} for~$Y_{i+1}$, and for~$Y_1$ it holds because~$F_0$ has no edges.

It remains to prove the claim.
For each~$i$ we order~$A$ uniformly at random, independently for the different indices, and divide this order into consecutive groups of size~$a_i$, one for each vertex of~$Y_i$ in some fixed order.
The map~$\pi_i$ sends each vertex of a group to the corresponding vertex of~$Y_i$.
Fix~$\ell\le n/2$ distinct pairs in~$A\times(Y_1\cup\cdots\cup Y_i)$ before choosing the maps.
The probability that all these pairs are edges of~$H_i$ is at most~$(2a_i/n)^\ell$.
Indeed, unless two of the edges impose contradictory requirements on the same map, we can expose the positions of their endpoints in~$A$ one at a time in the corresponding orders.
At each step at least~$n/2$ positions are still available and at most~$a_i$ of them give the required edge.

Fix~$q\le\gamma_i n$ and put~$\ell=\lceil(1+\delta)q\rceil$.
We choose~$a_{i+1}$ large enough that~$\gamma_i\le1/4$, so that~$\ell\le2q\le n/2$.
There are at most~$2n$ vertices in~$H_i$.
By the union bound the probability that some~$q$ vertices span at least~$\ell$ edges is at most
\[
  \binom{2n}{q}\binom{q^2}{\ell}
  \left(\frac{2a_i}{n}\right)^\ell
  \le \left(\frac{2\mathrm e n}{q}\right)^q
      \left(\frac{2\mathrm e a_i q}{n}\right)^\ell
  \le \left(Ca_i^2(q/n)^\delta\right)^q,
\]
where~$C$ is an absolute constant and we used~$(1+\delta)q\le\ell\le2q$.

We can now specify the sequence independently of~$m$ and~$n$.
Having chosen~$a_i$, we take a sufficiently large multiple~$a_{i+1}$ of~$a_i$ so that~$\gamma_i\le1/4$ and~$Ca_i^2\gamma_i^\delta\le1/2$.
For this sequence fix~$m$ as in the first part of the proof and let~$n$ tend to infinity through multiples of~$a_m$.
For each fixed~$i$ the last bound tends to zero for every fixed~$q$ and is at most~$2^{-q}$ throughout the range of summation.
Hence also its sum over~$1\le q\le\gamma_i n$ tends to zero.
As there are only finitely many indices~$i<m$, we can choose the maps so that the claim holds for all of them at the same time.
Using only the edges chosen in the first part of the proof now gives the desired graph~$G_d$.
\end{proof}

\vspace{-2mm}
\section{Algorithmic applications}\label{app:applications}

A natural next step will be to explore the algorithmic applications of the orders and neighborhood covers constructed in this paper.
For example, we would like to explore how the covers can be used in distributed algorithms and in the construction of distance oracles.
It would also be interesting to see whether the polynomial bound on the multiplicity leads to better bounds on the running time of the algorithm for first-order model checking in our work with Grohe and Kreutzer~\cite{GroheKreutzerSiebertz2017}.

Let us give a small example of how we can use the order of \cref{thm:main} to find a large packing and a small hitting set at the same time.
Let~$\mathcal F$ be a family of connected subgraphs of a graph~$G$.
A \emph{packing} is a subfamily of pairwise vertex-disjoint members of~$\mathcal F$ and a \emph{hitting set} is a set of vertices of~$G$ meeting every member of~$\mathcal F$.
We write~$\nu(\mathcal F)$ for the maximum size of a packing and~$\tau(\mathcal F)$ for the minimum size of a hitting set.

We use a small variation of the argument of Bousquet et al.~\cite[Theorem~6]{ShallowBrambles} for shallow brambles (see also Micek and Ueckerdt~\cite[Lemma~2]{MicekUeckerdtGrids} for pairwise intersecting subgraphs).
The point is that in each step we only need to hit the members of the family which meet one particular member.

\begin{lemma}\label{lem:packing-hitting}
Let~$r\ge1$ be an integer and let~$\mathcal F$ be a family of connected subgraphs of~$G$, each of radius at most~$r$.
Given the family~$\mathcal F$ and a vertex order~$L$ of~$G$, we can compute in polynomial time a packing~$\mathcal P$ and a hitting set~$X$ such that
\[
   |X|\le \scol_{4r-2}(G,L)\,|\mathcal P|.
\]
In particular, $\tau(\mathcal F)\le \scol_{4r-2}(G)\,\nu(\mathcal F)$.
\end{lemma}

\begin{proof}
For each~$F\in\mathcal F$ choose a center~$c_F$ of~$F$ and let~$v_F$ be the smallest vertex of~$N_{r-1}^F[c_F]$ in~$L$.
Starting with~$\mathcal P=X=\varnothing$, we choose among the remaining members of~$\mathcal F$ a subgraph~$F$ for which~$v_F$ is as large as possible in~$L$.
We add~$F$ to~$\mathcal P$, add all vertices of~$\SReach_{4r-2}[G,L,v_F]$ to~$X$ and remove~$F$ and all members meeting~$F$ from the family.
We repeat this step until the family is empty.

Clearly, $\mathcal P$ is a packing and we add at most~$\scol_{4r-2}(G,L)$ vertices to~$X$ in each step.
To see that we hit every member~$H$ removed in the step in which we choose~$F$, we may assume that~$v_F\notin V(H)$, as otherwise we hit~$H$ with~$v_F$ itself.
By our choice of~$F$ we then have~$v_H<_L v_F$.
Choose~$x\in V(F)\cap V(H)$ and walk from~$v_F$ via~$c_F$ to~$x$ in~$F$ and then from~$x$ via~$c_H$ to~$v_H$ in~$H$, always taking shortest paths in the respective subgraphs.
The length of this walk is at most~$(r-1)+r+r+(r-1)=4r-2$.
Every vertex on the first part of the walk except possibly~$x$ belongs to~$N_{r-1}^F[c_F]$.
Hence the first vertex smaller than~$v_F$ on the walk belongs to~$H$.
Stopping at this vertex and deleting repetitions, we see that it is strongly~$(4r-2)$-reachable from~$v_F$ and hence belongs to~$X$.
We can compute the centers and the required neighborhoods by breadth-first search.
To compute~$\SReach_{4r-2}[G,L,v_F]$ we start a breadth-first search at~$v_F$ and stop along each path as soon as we reach a smaller vertex or have taken~$4r-2$ steps.
\end{proof}

As~$|\mathcal P|\le\nu(\mathcal F)\le\tau(\mathcal F)\le|X|$, we approximate both problems within a factor of~$\scol_{4r-2}(G,L)$.
On every class of polynomial expansion the order of \cref{thm:main} therefore gives a polynomial-time algorithm with approximation factor polynomial in~$r$.

For example, if we take the subgraphs induced by the $r$-neighborhoods of all vertices, a hitting set is a distance-$r$ dominating set and a packing corresponds to a set of vertices at pairwise distance greater than~$2r$.
For these two problems Dvo\v r\'ak~\cite{DvorakDomination2013} gave an approximation guarantee in terms of the weak coloring numbers.

\par\bigskip
\Needspace{6\baselineskip}
\begingroup
\small
\noindent\textbf{Declaration on the use of AI.}
We resolved the question of Joret and Wood with the help of ChatGPT, to which we attribute the technical contributions of this paper.
In our conversations with ChatGPT about how to make the proofs easier to follow, we also arrived at the characterization of bounded and polynomial expansion in terms of neighborhood separators and projections given in Appendix~\ref{app:separators}.
\par
\endgroup

\end{document}